\pdfoutput=1
\documentclass[aps,prb,reprint,floatfix,amsmath,amssymb,superscriptaddress,longbibliography]{revtex4-2}
\usepackage{amsfonts,amsmath,amssymb,bm}
\usepackage{graphicx}
\ifdefined\pdfminorversion\pdfminorversion=7\relax\fi
\usepackage{color}
\usepackage{comment}
\usepackage{braket}
\usepackage{booktabs,array}
\usepackage{hyperref}
\hypersetup{colorlinks=true,linkcolor=blue,citecolor=blue,urlcolor=blue}

\begin{document}

\title{Non-Markovian dynamics of Floquet-driven inelastic heat engines}

\author{Jincheng Lu}\email{jinchenglu@usts.edu.cn}
\affiliation{Key Laboratory of Intelligent Optoelectronic Devices and Chips of Jiangsu Higher Education Institutions, School of Physical Science and Technology, Suzhou University of Science and Technology, Suzhou, 215009, China}
\affiliation{Advanced Technology Research Institute of Taihu Photon Center, School of Physical Science and Technology, Suzhou University of Science and Technology, Suzhou, 215009, China}

\author{Chen Wang}\email{wangchen@zjnu.cn}
\affiliation{Department of Physics, Zhejiang Normal University, Jinhua, Zhejiang 321004, China}

\begin{abstract}
We study how memory in a thermal photon reservoir affects the work
delivered by a periodically driven double quantum dot during startup.
For a narrow photon resonance, the delayed response transiently
increases the occupation of the Floquet state coupled most strongly
to the drain. The engine then recovers its initial work investment
sooner than a Markov calculation at the same spectrum predicts, even
though the populations remain farther from their stationary values
during the later stages of relaxation. The gain in accumulated net
work includes the cost of driving. A Laplace analysis of the
second-order secular transport equation explains how these dynamics
can yield the same stationary power: for integrable kernels and a
unique attracting stationary state, the integrated rates fix the
stationary currents, while the frequency dependence of the kernels
shifts the relaxation poles. After load optimization, the largest
mean net power in the range studied occurs at finite driving
amplitude, whereas the undriven engine attains the highest efficiency.
\end{abstract}

\maketitle

\section{Introduction}
\label{sec:introduction}

In a three-terminal thermoelectric conductor, heat drawn from one
reservoir can drive a charge current between two others held at the
same temperature~\cite{EntinWohlman2010,Sanchez2011,Jiang2012}.
Experiments with quantum-dot energy harvesters have demonstrated this
separation of heat supply and charge transport~\cite{Thierschmann2015,Jaliel2019}.
In the photon-assisted double dot considered here, an electron can
enter from the source, absorb a photon in an interdot transition,
and leave through the drain at a higher energy. This geometry makes it possible to vary the photon spectrum
independently of the electrical load~\cite{Jiang2013,Jordan2013,Jiang2018NearField,Lu2019Circuit,Wang2022Review}.
The stationary current then determines the electrical power at a
given bias~\cite{Benenti2017,Pekola2015NatPhys}. If the conductor starts empty,
however, it first draws charge from the leads. How much work it
delivers as transport develops depends on how the photon reservoir
redistributes that charge between the dots.

Periodic driving changes both the energies of the Floquet states
and their overlap with the two contacts~\cite{Shirley1965,Sambe1973,Grifoni1998,MoriReview}.
Photon-assisted tunneling and microwave spectroscopy of double dots
illustrate how a drive selects particular transitions~\cite{StaffordWingreen1996,Oosterkamp1998,PettaPRX16}.
Floquet sidebands then contribute to the charge current and the
energy dissipated in the leads~\cite{Kohler2005,Moskalets2002Floquet,Moskalets2002Dissipation,Arrachea2006Scattering}.
Earlier work on driven thermoelectrics and quantum heat engines
has shown how modulation can tune the balance of power and
efficiency~\cite{GelbwaserKlimovsky2013,GelbwaserKlimovsky2015,JuergensPRB13,Castro2025}.
For inelastic engines, we previously studied how coherence affects
conversion under adiabatic modulation and how strong driving reshapes
photon-assisted transport channels~\cite{Lu2024Coherence,Lu2025Floquet}.
In a Markov description, each photon channel samples the thermal
spectrum at its exchange frequency and acts on the occupations at
the time of the transition.

A narrow resonance in the photon bath changes this picture in two
ways. It favors channels near resonance, an effect already present
in a Markov description. It can also sustain photon correlations
while the leads fill or empty the dots. The photon-induced transfer
at a given time then depends on the earlier occupations~\cite{Nakajima1958,Zwanzig1960,BreuerLainePiiloVacchini2016,deVegaAlonso2017}.
In electronic nanostructures, correlations in the leads can alter
the transient current~\cite{Tu2008,Jin2008,Jin2010}, while calculations for driven electron pumps and thermal machines
show how particle and energy transport depend on reservoir structure
and coupling~\cite{SchallerNJP18,Restrepo2019Pumping,Brenes2020Tensor}. Studies of
dissipative two-state systems relate these changes in relaxation
to the frequency dependence of the reservoir response~\cite{Leggett1987,Zheng2004,DiVincenzoLoss2005,CaoWangZhengHe2021}.
In an inelastic engine the photons that excite electrons toward the
drain also supply heat. Can a delay in this transfer change the net
work extracted during relaxation even when the stationary currents
are unchanged?

An answer requires following the energy as well as the charge.
Transient cooling in absorption refrigerators and the dependence
of engine operation on reservoir contact times illustrate how a
stationary measurement can miss useful thermodynamic behavior~\cite{Mitchison2019Review,Mitchison2015Cooling,Ishizaki2023Switching}.
Memory can change the work per cycle or the maximum power of
thermal machines~\cite{Pezzutto2019,Abiuso2019,Ptaszynski2022}.
In a continuously driven conductor, the drive itself exchanges
work~\cite{Alicki1979,Szczygielski2013,Ludovico2014Energy,Ludovico2016Thermoelectrics,BrandnerPRX21},
and energy can be stored in the conductor and its coupling to the
reservoirs as the current builds up~\cite{Kato2016,Dou2018StrongCoupling,Dou2020Nonequilibrium,Boettcher2024Dynamics}.
The coupling energy can appreciably affect the inferred work output~\cite{Newman2017,Wiedmann2020,Shirai2021}.
We use the net work delivered during startup: the chemical work gained
by the electronic reservoirs less the work supplied by the drive.

Here we follow transport from an initially empty double dot, comparing
the dynamics with photon memory to its Markov limit at the same
spectrum and bias. The electronic contacts are Markovian in both calculations.
Within the second-order secular population equation, the integrated
kernels fix the stationary populations when those populations converge.
The frequency dependence of the transformed kernels gives the leading
shifts of the relaxation poles away from their Markov values. For the narrowest
resonance studied, delayed population transfer through the dominant photon channel
transiently increases the occupation of the state coupled most
strongly to the drain. The engine then recovers its initial work
investment earlier than the Markov reference, even though its occupations remain
farther from stationarity at later times. We also examine how the
drive changes the channel energies and contact couplings, and compare
the electrical loads that maximize mean net power and efficiency.

Section~\ref{sec:model} introduces the driven conductor and derives
the population dynamics. Section~\ref{sec:steady_state} defines
the currents and the work balance. Section~\ref{sec:floquet_control}
examines relaxation and the dependence of power and efficiency on
the drive and load. We summarize the results in
Sec.~\ref{sec:conclusions}.

\begin{figure}[!htbp]

\centering\includegraphics[width=8.5cm]{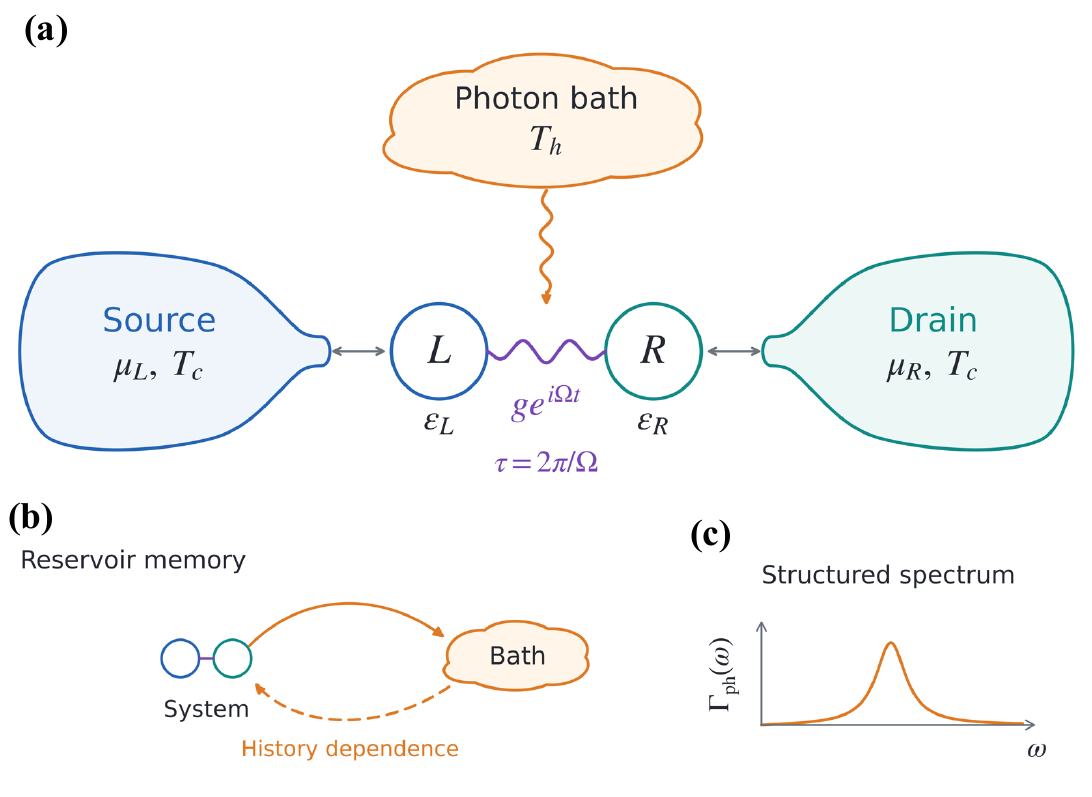}
\caption{Schematic of the driven inelastic conductor and photon-reservoir memory.
(a) Two localized electronic levels with energies $\epsilon_L$ and $\epsilon_R$ are coupled to the source and drain,
respectively. The electronic reservoirs have chemical potentials
$\mu_L$ and $\mu_R$ and a common temperature $T_c$.
The periodic coupling $g e^{i\Omega t}$ drives interlevel
transitions with period $2\pi/\Omega$, while a photon bath
at temperature $T_h$ mediates transitions through absorption
and emission. Strong Coulomb blockade permits at most one electron
in the conductor.
(b) The dashed return arrow represents reservoir memory:
earlier system states influence subsequent evolution.
(c) Schematic photon spectral density $\Gamma_{\mathrm{ph}}(\omega)$.
Together with the thermal photon occupations, its frequency
dependence determines the correlations entering the memory kernel.}
\label{fig:figure1}
\end{figure}

\section{Driven transport with reservoir memory}
\label{sec:model}

\subsection{Periodically driven system}
\label{subsec:driven_dqd}

The driven double quantum dot in Fig.~\ref{fig:figure1}(a) has two
localized, spinless levels, each coupled to an electronic lead.
A thermal photon bath induces transitions between the levels.
Strong Coulomb blockade restricts the system to the empty
state $|0\rangle$ and the singly occupied states
$|L\rangle$ and $|R\rangle$.
The projected annihilation operators are
$d_i=|0\rangle\langle i|$ for $i=L,R$.
We set $\hbar=k_{\mathrm B}=1$.

The total Hamiltonian is
\begin{equation}
H(t)=H_S(t)+H_B+V_{\mathrm{tun}}+V_{\mathrm{ph}},
\label{eq:total_hamiltonian}
\end{equation}
where $H_S(t)$ describes the driven conductor,
$H_B$ contains the three reservoirs, and
$V_{\mathrm{tun}}$ and $V_{\mathrm{ph}}$ describe electronic
tunneling and photon-assisted transitions, respectively.

We adopt the driving protocol of Ref.~\cite{Lu2025Floquet},
\begin{equation}
H_S(t)
=
\sum_{i=L,R}\epsilon_i d_i^\dagger d_i
+
g\left(
e^{i\Omega t}d_R^\dagger d_L
+
e^{-i\Omega t}d_L^\dagger d_R
\right),
\label{eq:driven_dqd_hamiltonian}
\end{equation}
where $\epsilon_i$ is the energy of level $i$,
$g\geq0$ is the driving amplitude, and
$\Omega>0$ is the driving frequency.
The interdot tunneling amplitude has period $2\pi/\Omega$ and no static component.

The reservoir Hamiltonian reads
\begin{equation}
H_B
=
\sum_{\alpha=L,R}\sum_k
\varepsilon_{\alpha k}c_{\alpha k}^\dagger c_{\alpha k}
+
\sum_q\omega_q a_q^\dagger a_q,
\label{eq:reservoir_hamiltonian}
\end{equation}
where $c_{\alpha k}$ annihilates an electron in state $k$
of reservoir $\alpha$, and $a_q$ annihilates a photon
of frequency $\omega_q>0$.
The coupling to the reservoirs is
\begin{subequations}
\label{eq:system_reservoir_couplings}
\begin{align}
V_{\mathrm{tun}}
&=
\sum_{\alpha=L,R}\sum_k
\left(
t_{\alpha k}d_\alpha^\dagger c_{\alpha k}
+\mathrm{H.c.}
\right),
\label{eq:tunneling_interaction}\\
V_{\mathrm{ph}}
&=
\left(d_L^\dagger d_R+d_R^\dagger d_L\right)
\sum_q\lambda_q\left(a_q+a_q^\dagger\right).
\label{eq:photon_interaction}
\end{align}
\end{subequations}
Here $t_{\alpha k}$ is the electron tunneling amplitude,
and the real coefficient $\lambda_q$ couples the
interlevel transition to photon mode $q$.
Photon absorption and emission transfer electrons between
the levels while preserving the total system occupation.
The electronic reservoirs are maintained in
grand-canonical equilibrium at a common temperature
$T_L=T_R=T_c$ and chemical potentials $\mu_L$ and $\mu_R$.
The photon bath is in thermal equilibrium at
temperature $T_h>T_c$ with zero chemical potential.

\subsection{Floquet representation}
\label{subsec:floquet_channels}

The transformation
$R(t)=\exp[i\Omega t\,d_R^\dagger d_R]$
removes the explicit time dependence of the system Hamiltonian.
Writing $|\psi(t)\rangle=R(t)|\widetilde\psi(t)\rangle$,
we obtain
\begin{equation}
\begin{aligned}
H_F
&=R^\dagger(t)H_S(t)R(t)-iR^\dagger(t)\dot R(t)\\
&=\epsilon_L d_L^\dagger d_L
+(\epsilon_R+\Omega)d_R^\dagger d_R
+g(d_R^\dagger d_L+d_L^\dagger d_R).
\end{aligned}
\label{eq:floquet_hamiltonian}
\end{equation}
Since $R(t+2\pi/\Omega)=R(t)$, the propagator has the
exact Floquet form
$U_S(t)=R(t)e^{-iH_Ft}$~\cite{Shirley1965,Sambe1973,Bukov}.

The effective detuning is
$\delta=\epsilon_R-\epsilon_L+\Omega$,
and the quasienergy splitting is
$\omega_0=\sqrt{\delta^2+4g^2}$.
The occupied eigenstates are
$|+\rangle=\sin(\theta/2)|L\rangle+\cos(\theta/2)|R\rangle$
and
$|-\rangle=\cos(\theta/2)|L\rangle-\sin(\theta/2)|R\rangle$,
where the mixing angle $\theta\in[0,\pi]$ satisfies
$\cos\theta=\delta/\omega_0$ and
$\sin\theta=2g/\omega_0$.
The corresponding quasienergies are
$\varepsilon_\pm
=(\epsilon_L+\epsilon_R+\Omega\pm\omega_0)/2$.
The empty state remains unchanged, with $\varepsilon_0=0$.

The Floquet solutions are
$|\psi_r(t)\rangle=e^{-i\varepsilon_r t}|u_r(t)\rangle$,
with periodic modes $|u_r(t)\rangle=R(t)|r\rangle$
for $r=0,\pm$.
We use the basis $\{|0\rangle,|+\rangle,|-\rangle\}$
for the transport dynamics below.
Appendix~\ref{app:floquet} gives the diagonalization and
the frequency decomposition of the system--reservoir
coupling operators.

\subsection{Master equation with reservoir memory}
\label{subsec:master_equation}

We describe the reduced dynamics in the interaction picture
defined by $U_S(t)=R(t)e^{-iH_Ft}$ and the free reservoir
Hamiltonian, with
$\rho_I(t)=U_S^\dagger(t)\rho(t)U_S(t)$.
For a factorized initial state
$\varrho(0)=\rho(0)\otimes\rho_B$, where
$\rho_B=\rho_L\otimes\rho_R\otimes\rho_h$,
the second-order Born equation reads~\cite{breuer02}
\begin{equation}
\dot\rho_I(t)
=
-\int_0^t dt'\,
\operatorname{Tr}_B
\left[
V_I(t),
\left[
V_I(t'),\rho_I(t')\otimes\rho_B
\right]
\right],
\label{eq:born_memory_equation}
\end{equation}
where $V_I(t)$ is the interaction-picture form of
$V_{\mathrm{tun}}+V_{\mathrm{ph}}$.
The reservoir coupling operators have zero thermal mean,
so the first-order contribution vanishes; the independent
reservoirs contribute additively at second order.
Appendix~\ref{app:nonmarkov_derivation} gives the
microscopic derivation.

For the electronic contacts, the Floquet decomposition is
$d_{\alpha,I}(t)
=\sum_{r=\pm}A_{\alpha r}e^{-iE_{\alpha r}t}$,
where $A_{\alpha r}=v_{\alpha r}|0\rangle\langle r|$
and $v_{\alpha r}=\langle\alpha|r\rangle$.
The electron exchange energies are
$E_{Lr}=\varepsilon_r$ and
$E_{Rr}=\varepsilon_r-\Omega$.
An electron exchanged with the right lead thus carries an energy
shifted by one drive quantum, as in photon-assisted tunneling
\cite{TienGordon1963,PlateroAguado2004}.
We take the electronic correlation times to be short compared with
the relaxation time and resolve the electronic Floquet channels for
$\omega_0\gg\Gamma_{\mathrm{rel}}$, where
$\Gamma_{\mathrm{rel}}$ denotes a characteristic
dissipative rate.
The Markov and secular reductions then give
the electronic Liouvillian
\cite{breuer02,Harbola2006Transport,KohlerDittrichHanggi1997,BreuerPetruccione1997}
\begin{equation}
\mathcal L_{\alpha,I}X
=
\sum_{r=\pm}
\left(
\mathcal D[L_{\alpha r}^{\mathrm{in}}]
+
\mathcal D[L_{\alpha r}^{\mathrm{out}}]
\right)X,
\label{eq:electronic_markov_liouvillian}
\end{equation}
with
$\mathcal D[L]X=LXL^\dagger-\{L^\dagger L,X\}/2$
the Lindblad dissipator~\cite{Gorini1976,lindblad}.
In the wide-band approximation, injection and extraction
are described by
$L_{\alpha r}^{\mathrm{in}}
=\sqrt{\Gamma_\alpha f_\alpha(E_{\alpha r})}\,
A_{\alpha r}^\dagger$
and
$L_{\alpha r}^{\mathrm{out}}
=\sqrt{\Gamma_\alpha[1-f_\alpha(E_{\alpha r})]}\,
A_{\alpha r}$.
Here $\Gamma_\alpha$ is the tunneling rate and
$f_\alpha(E)=[e^{(E-\mu_\alpha)/T_c}+1]^{-1}$.
The electronic correlation time depends on both the
tunneling spectrum and the Fermi distribution~\cite{Schaller2014}.

The photon coupling contains three Floquet frequency pairs.
Writing $S=d_L^\dagger d_R+d_R^\dagger d_L$, its
interaction-picture form is
$S_I(t)=\sum_{j=0}^{2}
(A_je^{-i\nu_jt}+A_j^\dagger e^{i\nu_jt})$.
The components are
$A_0=\sin(\theta/2)\cos(\theta/2)
(|+\rangle\langle+|-|-\rangle\langle-|)$,
$A_1=\cos^2(\theta/2)|-\rangle\langle+|$,
and $A_2=-\sin^2(\theta/2)|-\rangle\langle+|$,
with signed frequencies
$\nu_0=\Omega$, $\nu_1=\omega_0-\Omega$,
and $\nu_2=\omega_0+\Omega$.
The electronic and photon decompositions are derived in
Appendix~\ref{app:floquet}.

Writing the photon interaction as
$V_{\mathrm{ph},I}(t)=S_I(t)\otimes B_{\mathrm{ph}}(t)$, with
$B_{\mathrm{ph}}(t)$ the freely evolving bath operator
$B_{\mathrm{ph}}=\sum_q\lambda_q(a_q+a_q^\dagger)$, we obtain the kernel
\begin{equation}
\begin{aligned}
\mathcal K_{\mathrm{ph}}(t,t')X
={}&-C_{\mathrm{ph}}(t-t')
\big[S_I(t),S_I(t')X\big]\\
&-C_{\mathrm{ph}}(t'-t)
\big[XS_I(t'),S_I(t)\big].
\end{aligned}
\label{eq:photon_memory_kernel}
\end{equation}
Here $X$ is a system operator and
$C_{\mathrm{ph}}(t-t')
=\langle B_{\mathrm{ph}}(t)B_{\mathrm{ph}}(t')\rangle_h$
is the thermal photon correlation function.
Its decay sets the range of time delays sampled by the kernel
[Fig.~\ref{fig:figure1}(b)].
Combining the electronic and photon contributions gives
\begin{equation}
\dot\rho_I(t)
=
\sum_{\alpha=L,R}\mathcal L_{\alpha,I}\rho_I(t)
+
\int_0^t dt'\,
\mathcal K_{\mathrm{ph}}(t,t')\rho_I(t').
\label{eq:electronic_markov_photon_memory}
\end{equation}

The photon correlations are determined by the spectral density
$\Gamma_{\mathrm{ph}}(\omega)
=2\pi\sum_q\lambda_q^2\delta(\omega-\omega_q)$
and the thermal occupation
$n_h(\omega)=[e^{\omega/T_h}-1]^{-1}$
for $\omega>0$~\cite{Weiss2012}.
Their relation to $C_{\mathrm{ph}}(\tau)$ is given in
Eq.~\eqref{eq:app_photon_correlation}.
The Fourier transform of the correlation function,
$\gamma_{\mathrm{ph}}(\omega)
=\int_{-\infty}^{\infty}d\tau\,
e^{i\omega\tau}C_{\mathrm{ph}}(\tau)$,
satisfies
$\gamma_{\mathrm{ph}}(\omega)
=\Gamma_{\mathrm{ph}}(\omega)[n_h(\omega)+1]$
and
$\gamma_{\mathrm{ph}}(-\omega)
=\Gamma_{\mathrm{ph}}(\omega)n_h(\omega)$.
It follows that
$\gamma_{\mathrm{ph}}(-\omega)
=e^{-\omega/T_h}\gamma_{\mathrm{ph}}(\omega)$~\cite{breuer02}.

For the numerical calculations, we use a thermal photon
environment dominated by a damped electromagnetic resonance,
as can arise from a cavity or resonator mode coupled to an
Ohmic loss bath
\cite{SchallerNJP18,YingHuo2024}.
We model this environment with the underdamped
Brownian-oscillator spectral density \cite{DijkstraTanimura2015},
$\Gamma_{\mathrm{ph}}(\omega)
=4\Gamma_0\kappa\omega_b^2\omega/
[(\omega^2-\omega_b^2)^2+4\kappa^2\omega^2]$,
where $\Gamma_0>0$ sets the coupling scale,
$\omega_b>0$ is the natural frequency of the resonance,
and $0<\kappa<\omega_b$ is its damping rate.
For $\kappa\ll\omega_b$, the spectrum is approximately
Lorentzian near $\omega_b$, with half-width $\kappa$.
The resonant contribution to the thermal correlations
decays on the scale $\kappa^{-1}$, while thermal
occupations introduce additional time scales.
Thus changing the linewidth changes both the correlation time of the
resonant contribution and the coupling at the Floquet frequencies.

We obtain closed population dynamics by secularly averaging
the photon kernel over its distinct signed frequencies
$\{\pm\nu_0,\pm\nu_1,\pm\nu_2\}$.
We assume that their separations are large compared with
$\Gamma_{\mathrm{rel}}$~\cite{Grifoni1998,HoneKetzmerickKohn2009,MoriReview}.
On timescales longer than the inverse frequency separations,
this averaging decouples the Floquet populations from
coherences while retaining the memory integral.
The populations in the interaction and rotating frames coincide:
$p_r(t)=\langle r|\rho_I(t)|r\rangle
=\langle r|\widetilde\rho(t)|r\rangle$
for $r=0,\pm$.
Here the tilde denotes the rotating frame introduced above.

For the state-changing channels $j=1,2$, the population
kernels are
$k_j^{d,u}(\tau)
=2|\langle -|A_j|+\rangle|^2
\operatorname{Re}[C_{\mathrm{ph}}(\tau)e^{\pm i\nu_j\tau}]$,
where $d$ and $u$ denote $+\to-$ and $-\to+$ transitions,
respectively.
The squared matrix elements are $\cos^4(\theta/2)$
for $j=1$ and $\sin^4(\theta/2)$ for $j=2$.
The net population-transfer flux through either channel is
\begin{equation}
\begin{aligned}
F_j(t)=\int_0^t d\tau\,
\Big[
k_j^d(\tau)p_+(t-\tau)
-k_j^u(\tau)p_-(t-\tau)
\Big].
\end{aligned}
\label{eq:memory_photon_transfer}
\end{equation}
Positive $F_j$ denotes net transfer from $|+\rangle$
to $|-\rangle$.
The photon contributions to $\dot p_+$ and $\dot p_-$
are therefore $-\sum_jF_j$ and $+\sum_jF_j$,
while $p_0$ is unchanged.
The diagonal component $A_0$ cancels from the population
balance but contributes to photon energy exchange.
The kernels and complete population equations are derived in
Appendix~\ref{app:nonmarkov_derivation},
Eqs.~\eqref{eq:app_photon_population_kernels}
and~\eqref{eq:app_population_memory_equations}.

\subsection{Memory corrections to relaxation dynamics}

To construct the Markov reference, we replace the earlier populations
in the photon integral by their present values and extend the delay
integral to infinity.
This short-memory reduction applies when
$\Gamma_{\mathrm{rel}}\tau_B\ll1$, where $\tau_B$
characterizes the thermal correlation decay.
It gives the coefficients $\gamma_{\mathrm{ph}}(\pm\nu_j)$,
with the channel weights contained in $A_j$~\cite{Szczygielski2014Floquet}.
We retain all three photon components and compare the two
descriptions at the same spectrum, system parameters,
initial state, and Floquet secular reduction.

The effect of memory on relaxation becomes explicit in
Laplace space~\cite{Doetsch1974}.
For $\boldsymbol p(t)=(p_0,p_+,p_-)^{\mathsf T}$, define
$\widehat{\boldsymbol p}(z)
=\int_0^\infty dt\,e^{-zt}\boldsymbol p(t)$
and
$\widehat k_j^{d,u}(z)
=\int_0^\infty d\tau\,e^{-z\tau}k_j^{d,u}(\tau)$
for $\operatorname{Re}z>0$.
The population equations give
\begin{equation}
\widehat{\boldsymbol p}(z)
=
\left[
z\mathbb I-\mathbb W_{\mathrm{el}}
-\widehat{\mathbb K}_{\mathrm{ph}}(z)
\right]^{-1}\boldsymbol p(0),
\label{eq:laplace_population_solution}
\end{equation}
where $\mathbb I$ is the identity matrix,
$\mathbb W_{\mathrm{el}}$ describes electronic injection
and extraction, and
$\widehat{\mathbb K}_{\mathrm{ph}}(z)$ contains the
transformed photon kernels.
The latter follows from
$\widehat F_j(z)
=\widehat k_j^d(z)\widehat p_+(z)
-\widehat k_j^u(z)\widehat p_-(z)$
and the opposite signs of the photon fluxes in the two
occupied-state equations.
Its explicit matrix is given in
Appendix~\ref{app:nonmarkov_derivation}.

The Markov generator is
$\mathbb W_0=\mathbb W_{\mathrm{el}}
+\widehat{\mathbb K}_{\mathrm{ph}}(0)$.
If the kernels are integrable and the populations converge
to a unique attracting stationary state, both descriptions satisfy
$\mathbb W_0\boldsymbol p^{\mathrm{ss}}=0$
and $\sum_rp_r^{\mathrm{ss}}=1$.
The two descriptions then give the same stationary occupations.
Their relaxation can differ because only the memory equation retains
the $z$ dependence of
$\widehat{\mathbb K}_{\mathrm{ph}}(z)$.

The Markov generator has a zero eigenvalue associated with
the stationary state and two relaxation eigenvalues,
\begin{equation}
\lambda_{1,2}
=
\frac{
\operatorname{tr}\mathbb W_0
\pm\sqrt{
2\operatorname{tr}(\mathbb W_0^2)
-(\operatorname{tr}\mathbb W_0)^2
}
}{2}.
\label{eq:markov_relaxation_poles}
\end{equation}
The nonzero eigenvalues govern relaxation toward periodic
operation, as in the spectral analysis of Floquet Lindbladians \cite{LandiPRA18}.
For the memory equation, write
$\det[z\mathbb I-\mathbb W_{\mathrm{el}}
-\widehat{\mathbb K}_{\mathrm{ph}}(z)]=z\Phi(z)$,
with
$\Phi(z)=(z-\lambda_1)(z-\lambda_2)+\Delta\Phi(z)$.
The term $\Delta\Phi(z)$ contains the kernel dependence
discarded by the Markov approximation; its channel
expression is given in
Eq.~\eqref{eq:app_memory_characteristic_correction}.
For a small memory correction and distinct simple reference
poles, expanding $\Phi(z)$ about $\lambda_\ell$ gives
\begin{equation}
z_\ell
\simeq
\lambda_\ell
-\frac{\Delta\Phi(\lambda_\ell)}
{\lambda_\ell-\lambda_{\bar\ell}},
\label{eq:first_order_memory_pole}
\end{equation}
where $(\ell,\bar\ell)=(1,2)$ or $(2,1)$. The transformed kernels
must be analytic near the reference poles, by continuation if needed.

The shifted poles determine the decay rates
$-\operatorname{Re}z_\ell$ and oscillation frequencies
$|\operatorname{Im}z_\ell|$ of the associated modes.
Equation~\eqref{eq:first_order_memory_pole} gives the leading shift
from the Markov poles. To refine an isolated root, we solve
$\Phi(z)=0$ through Newton iteration,
\begin{equation}
z_\ell^{[n+1]}
=
z_\ell^{[n]}
-
\frac{\Phi(z_\ell^{[n]})}
{\Phi'(z_\ell^{[n]})},
\label{eq:memory_pole_refinement}
\end{equation}
starting from $z_\ell^{[0]}=\lambda_\ell$.
Here the prime denotes differentiation with respect to $z$.
Appendix~\ref{app:nonmarkov_derivation} gives the explicit update
and the residues of the corresponding poles. For the transport
calculations we solve Eq.~\eqref{eq:app_population_memory_equations}
in the time domain, retaining the full convolution of the second-order
photon kernels with the populations.

\section{Transport and energy conversion}
\label{sec:steady_state}

We define reservoir currents as positive into the conductor
and driving power as positive when the drive supplies work.
Time-dependent quantities describe evolution from the initial
state; stationary currents and powers, written without a time
argument, denote averages over one driving period.

\subsection{Particle current and electrical output}
\label{subsec:stationary_current}

For the Markovian electronic contacts, injection and
extraction give the particle current~\cite{Harbola2006Transport}
\begin{equation}
\begin{aligned}
I_\alpha^N(t)
={}&\sum_{r=\pm}\Gamma_\alpha|v_{\alpha r}|^2
\Big\{f_\alpha(E_{\alpha r})p_0(t)\\
&\qquad-[1-f_\alpha(E_{\alpha r})]p_r(t)\Big\},
\end{aligned}
\label{eq:stationary_particle_current}
\end{equation}
where $E_{Lr}=\varepsilon_r$ and
$E_{Rr}=\varepsilon_r-\Omega$.
The contact amplitudes $v_{\alpha r}$ are defined in
Sec.~\ref{subsec:master_equation}.
Photon memory affects the current through the evolution
of the Floquet populations $p_r(t)$.

Particle conservation gives
$I_L^N(t)+I_R^N(t)=\partial_t[p_+(t)+p_-(t)]$.
The electrical power delivered to the reservoirs is
$P_{\mathrm{el}}(t)=-\sum_\alpha\mu_\alpha I_\alpha^N(t)$,
including the chemical work associated with
charging~\cite{Esposito2015NEGF}.
For fixed chemical potentials, the electrical work delivered over
$[0,t_f]$ is
\begin{equation}
W_{\mathrm{el}}(t_f)
=-\sum_{\alpha=L,R}\mu_\alpha
\int_0^{t_f}dt\,I_\alpha^N(t).
\label{eq:finite_time_electrical_output}
\end{equation}

The stationary populations follow from the integrated
population balance and
$\sum_rp_r^{\mathrm{ss}}=1$, as detailed in
Appendix~\ref{app:stationary_solution}.
Constant Floquet populations correspond to periodic
stationary operation in the laboratory frame
\cite{BreuerHuberPetruccione2000,Szczygielski2014Floquet}.
In this limit,
$I=I_L^N=-I_R^N$ and
$P_{\mathrm{el}}=(\mu_R-\mu_L)I$~\cite{Esposito2009Thermoelectric}.
For $\mu_R>\mu_L$, positive $I$ produces electrical work
against the chemical-potential bias.
The stopping bias is the stationary load at which $I=0$.

\subsection{Heat currents, driving power, and efficiency}
\label{subsec:thermodynamics}

The electronic energy and heat currents are
$J_\alpha^E(t)=-d\langle H_\alpha\rangle/dt$
and
$J_\alpha^Q(t)=J_\alpha^E(t)-\mu_\alpha I_\alpha^N(t)$~\cite{CuetaraNJP15,BrandnerPRX21}.
For the Markovian electronic contacts,
\begin{equation}
\begin{aligned}
J_\alpha^Q(t)
={}&\sum_{r=\pm}(E_{\alpha r}-\mu_\alpha)
\Gamma_\alpha|v_{\alpha r}|^2\\
&\times\Big\{f_\alpha(E_{\alpha r})p_0(t)
-[1-f_\alpha(E_{\alpha r})]p_r(t)\Big\}.
\end{aligned}
\label{eq:electronic_heat_currents}
\end{equation}
The photon heat current is
$J_h^Q(t)=-d\langle H_{\mathrm{ph}}\rangle/dt$.
It follows from the energy-weighted correlation
$C_{\mathrm{ph},E}(\tau)
=i\partial_\tau C_{\mathrm{ph}}(\tau)$
through Eq.~\eqref{eq:app_secular_photon_memory_current},
including both state-changing and state-preserving
photon exchange.

The driving power is
$P_{\mathrm{drv}}(t)
=\operatorname{Tr}_S[\rho(t)\partial_tH_S(t)]$~\cite{Alicki1979}.
The accumulated photon heat input and driving work over
the interval $[0,t_f]$ are
\begin{subequations}
\label{eq:accumulated_heat_and_drive}
\begin{align}
Q_h(t_f)
&=\int_0^{t_f}dt\,J_h^Q(t),
\label{eq:finite_time_photon_heat}\\
W_{\mathrm{drv}}(t_f)
&=\int_0^{t_f}dt\,P_{\mathrm{drv}}(t).
\label{eq:finite_time_driving_work}
\end{align}
\end{subequations}
Subtracting the driving work from the electrical output
gives the net extracted work:
\begin{equation}
\begin{aligned}
W_{\mathrm{net}}(t_f)
&=W_{\mathrm{el}}(t_f)-W_{\mathrm{drv}}(t_f)\\
&=\int_0^{t_f}dt\,
\left[P_{\mathrm{el}}(t)-P_{\mathrm{drv}}(t)\right],
\end{aligned}
\label{eq:finite_time_net_work}
\end{equation}
By the first law,
$W_{\mathrm{net}}=Q_L+Q_R+Q_h-\Delta E_S-\Delta E_{\mathrm{int}}$,
where $Q_\alpha(t_f)=\int_0^{t_f}dt\,J_\alpha^Q(t)$
for $\alpha=L,R$.
Here $\Delta E_S$ and $\Delta E_{\mathrm{int}}$ are
the changes in
$\operatorname{Tr}_S[\rho(t)H_S(t)]$ and
$\langle V_{\mathrm{tun}}+V_{\mathrm{ph}}\rangle$
between $0$ and $t_f$, respectively~\cite{Kato2016,Popovic2021Heat}.
In the numerical treatment the photon interaction energy is retained;
the Markovian leads do not resolve the buildup of contact correlations.
Appendix~\ref{app:stationary_solution} derives the reservoir currents
and the right-dot charge balance used to evaluate the driving power.

For positive photon heat input and net work output,
we use the mean net power and net conversion efficiency,
\begin{subequations}
\label{eq:finite_time_performance}
\begin{align}
\overline P_{\mathrm{net}}(t_f)
&=\frac{W_{\mathrm{net}}(t_f)}{t_f},
\label{eq:finite_time_mean_net_power}\\
\eta_{\mathrm{net}}(t_f)
&=\frac{W_{\mathrm{net}}(t_f)}{Q_h(t_f)}.
\label{eq:finite_time_net_efficiency}
\end{align}
\end{subequations}
Electrical-engine operation additionally requires
$W_{\mathrm{el}}(t_f)>0$.
The mean photon heat input and driving power shown
below are $Q_h(t_f)/t_f$ and $W_{\mathrm{drv}}(t_f)/t_f$.
Comparisons at a given $t_f$ use the same initial state.

In periodic stationary operation, the net efficiency
$\eta_{\mathrm{net}}
=(P_{\mathrm{el}}-P_{\mathrm{drv}})/J_h^Q$
satisfies the Carnot bound
$\eta_{\mathrm{net}}\leq1-T_c/T_h$
for positive photon heat input and net work output,
with $T_h>T_c$~\cite{Szczygielski2013}.
Appendix~\ref{app:stationary_solution} derives the
stationary currents and driving power and establishes
their agreement with the same-spectrum Markov reference
under the stated convergence conditions.

Photon exchange that preserves the Floquet populations
still contributes to energy flow
\cite{CuetaraNJP15,Donvil2018FloquetThermodynamics}.
In stationary operation, this process dissipates drive
work into the photon reservoir.
Reducing the coupling at $\Omega$, while keeping the
electronic and state-changing photon coefficients fixed,
leaves the stationary electrical output unchanged
but lowers the driving power and improves the net
efficiency in the heat-engine regime.

\begin{figure}[!htbp]

\centering\includegraphics[width=8.5cm]{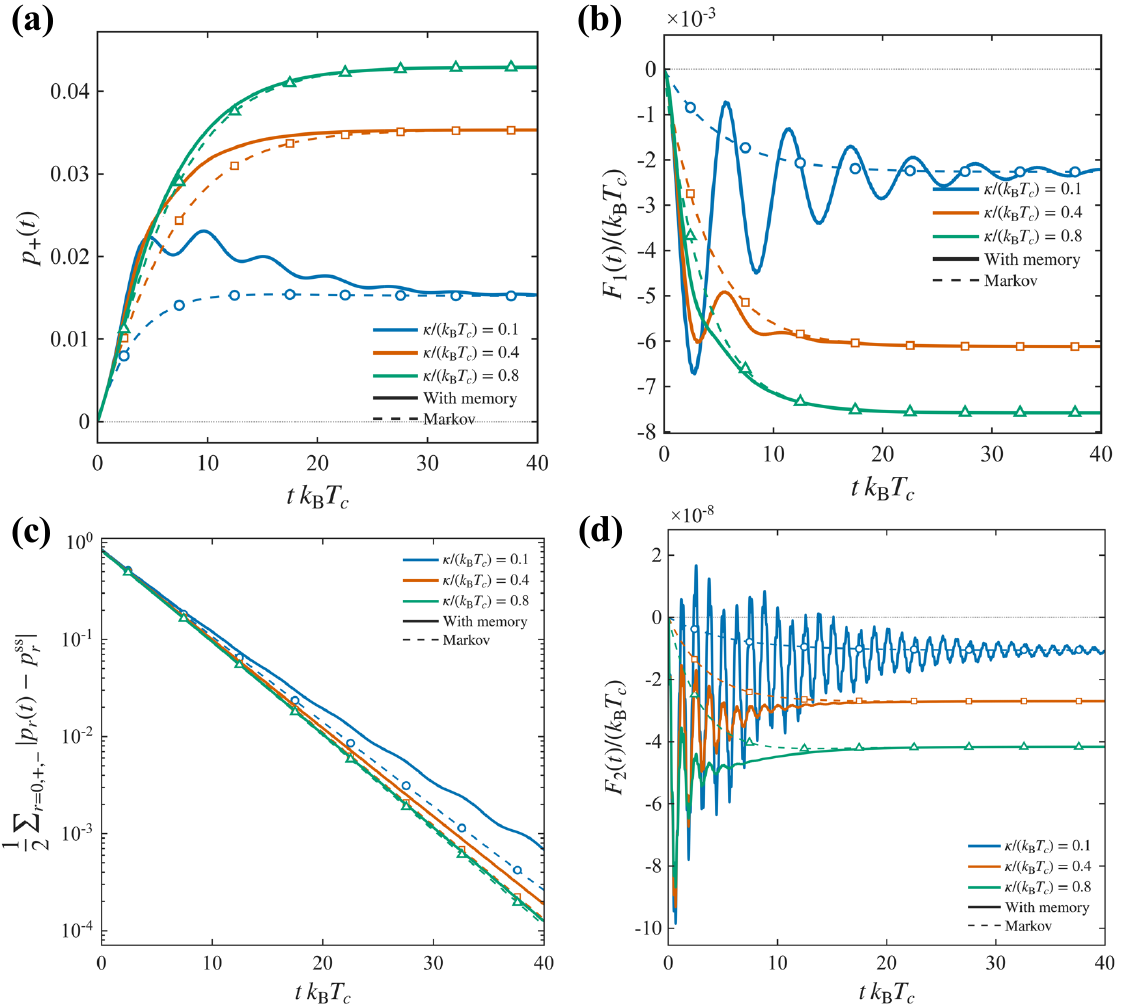}
\caption{
Photon-reservoir memory in population relaxation and
interstate transfer.
(a) Upper Floquet-state population $p_+(t)$.
(b) Net population-transfer flux $F_1(t)$.
(c) Distance from the stationary distribution,
$\frac{1}{2}\sum_{r=0,+,-}|p_r(t)-p_r^{\mathrm{ss}}|$,
on a logarithmic scale; $p_r^{\mathrm{ss}}$ refers to the same spectrum.
(d) Net population-transfer flux $F_2(t)$.
Positive $F_j$ denotes transfer from $|+\rangle$ to $|-\rangle$.
Solid lines retain photon memory; dashed lines with open
symbols show the Markov reference for the same spectrum
and initial state.
Blue, orange, and green curves correspond to
$\kappa/(k_{\mathrm B}T_c)=0.1$, $0.4$, and $0.8$,
respectively.
The initially empty conductor is uncorrelated with the reservoirs.
Parameters are $T_h=8T_c$, $\epsilon_L=0$,
$\epsilon_R=14$, $g=2$, $\Omega=2$,
$\Gamma_L=\Gamma_R=0.20$, $\Gamma_0=0.012$,
$\omega_b=13.5$, $\mu_L=1.5$, and $\mu_R=10.5$.
Energies, frequencies, and coupling parameters are
in units of $k_{\mathrm B}T_c$, with $\hbar=1$.
Time is in units of $(k_{\mathrm B}T_c)^{-1}$ and flux in $k_{\mathrm B}T_c$.
}
\label{fig:figure2}
\end{figure}

\section{Floquet control of work extraction}
\label{sec:floquet_control}

We first follow the engine from an empty conductor to sustained charge
transport, relating the transient occupations to the work delivered
during startup. We then examine how the drive and electrical load set
the mean net power and efficiency over a common operating interval.

\subsection{Reservoir memory during relaxation}
\label{subsec:memory_relaxation}

Figure~\ref{fig:figure2} follows the buildup of photon-assisted
transport as electrons enter the initially empty device. For each
linewidth $\kappa$, the evolution with memory is compared with the
Markov reference for exactly the same spectrum. This comparison holds
the integrated transition rates fixed; changing $\kappa$ between
comparisons also changes those rates.

For the narrowest spectrum, $\kappa=0.1k_{\mathrm B}T_c$, the upper-state
population overshoots its stationary value and oscillates as it relaxes
[Fig.~\ref{fig:figure2}(a)]. The origin of the overshoot is visible in
the first photon flux [Fig.~\ref{fig:figure2}(b)]: negative $F_1$
transfers population from $|-\rangle$ to $|+\rangle$. At this detuning
the lower state lies mainly on the source dot and the upper state
mainly on the drain dot, so this transfer feeds the state from which
electrons are most readily extracted. The narrow resonance leaves a
signature in the timing of the transfer. The resonant kernel terms
contain $\cos[(\omega-\nu_1)\tau]$; for spectral weight concentrated
near $\omega_b$, they oscillate at approximately
$|\nu_1-\omega_b|$ with an envelope that decays on the scale
$\kappa^{-1}$. Convolution with the changing occupations gives
the damped modulation in $F_1$. It weakens as the linewidth increases.

The overshoot is not a sign of faster population relaxation.
For the narrowest spectrum the population distribution stays farther
from its stationary value than the Markov distribution over the later
part of the interval [Fig.~\ref{fig:figure2}(c)]. The second photon flux,
$F_2$, oscillates more rapidly but is about five orders of magnitude
smaller [Fig.~\ref{fig:figure2}(d)]. Both channels connect the same
states, but the second has a much smaller matrix-element weight,
$\sin^4(\theta/2)$ instead of $\cos^4(\theta/2)$. Its frequency,
$\nu_2\simeq18.5k_{\mathrm B}T_c$, also lies farther from the resonance
at $13.5k_{\mathrm B}T_c$ than $\nu_1\simeq14.5k_{\mathrm B}T_c$.
The first channel therefore controls most of the redistribution.

\begin{figure}[!htbp]

\centering\includegraphics[width=8.5cm]{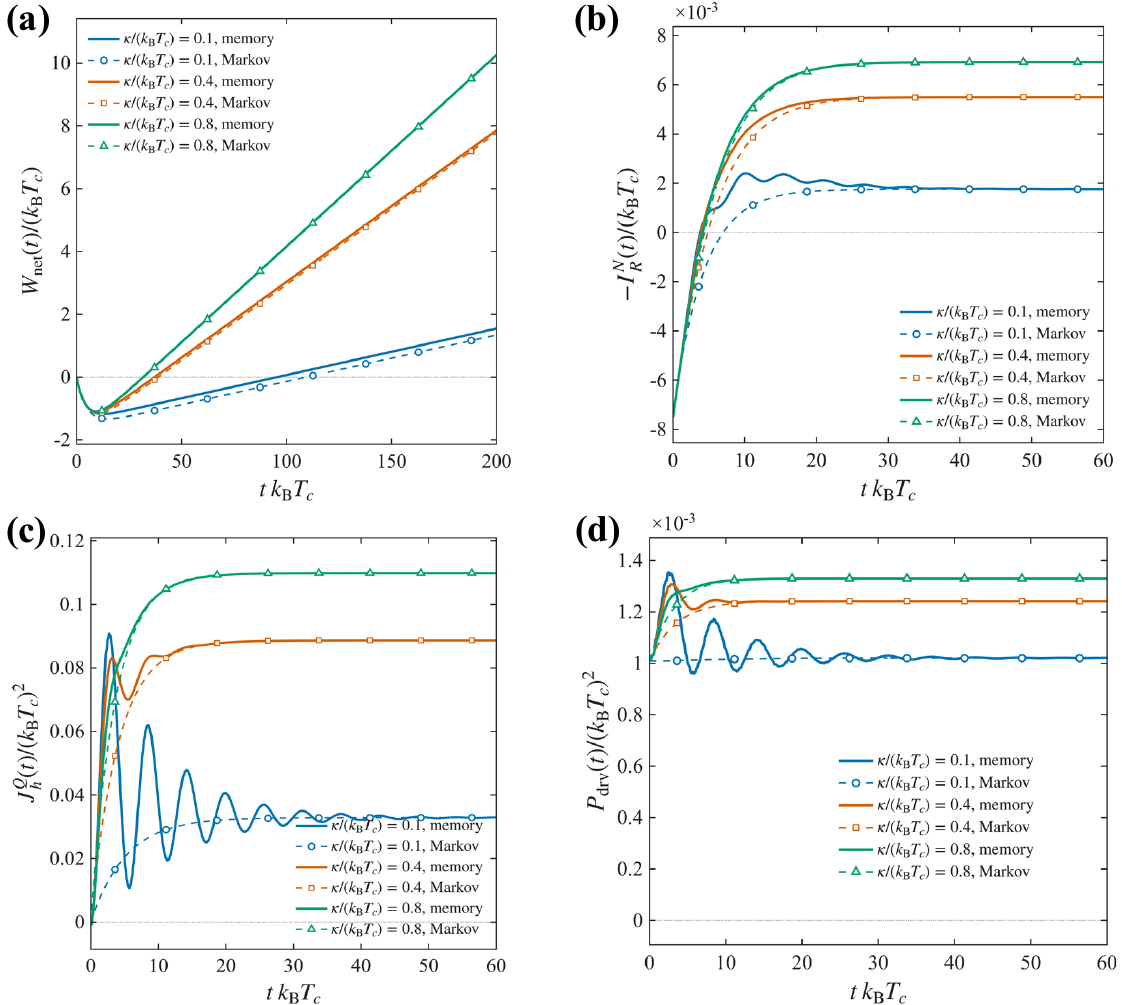}
\caption{
Transient transport and energy conversion.
(a) Accumulated net work $W_{\mathrm{net}}(t)$.
(b) Particle current into the drain, $-I_R^N(t)$.
(c) Photon heat current $J_h^Q(t)$.
(d) Driving power $P_{\mathrm{drv}}(t)$.
Solid lines retain photon memory; dashed lines with open
symbols show the Markov reference for the same spectrum.
Blue, orange, and green curves correspond to
$\kappa/(k_{\mathrm B}T_c)=0.1$, $0.4$, and $0.8$,
respectively.
The conductor is initially empty.
Parameters are $T_h=8T_c$, $\epsilon_L=0$,
$\epsilon_R=14$, $g=2$, $\Omega=2$,
$\Gamma_L=\Gamma_R=0.20$, $\Gamma_0=0.012$,
$\omega_b=13.5$, $\mu_L=1.5$, and $\mu_R=10.5$.
Work and particle current are in units of $k_{\mathrm B}T_c$,
and heat current and power in $(k_{\mathrm B}T_c)^2$.
}
\label{fig:figure3}
\end{figure}

What matters for work extraction is how much current flows while the
occupations relax. Figure~\ref{fig:figure3}(a) shows the accumulated
net work: it initially falls below zero and then rises as transport
becomes established. For $\kappa=0.1k_{\mathrm B}T_c$, the engine
recovers the startup investment at about $t=100/(k_{\mathrm B}T_c)$
with memory, compared with $110/(k_{\mathrm B}T_c)$ in the Markov
reference. By $t=150/(k_{\mathrm B}T_c)$, the accumulated net work is
about $0.8k_{\mathrm B}T_c$ with memory and $0.6k_{\mathrm B}T_c$ in
the Markov calculation.
Thus the dynamics that remains farther from stationarity yields
positive net work sooner.

The drain current in Fig.~\ref{fig:figure3}(b) connects this work gain
to the upper-state occupation. The current starts negative as electrons
enter the empty device from the drain. Once photon absorption feeds
$|+\rangle$, extraction dominates; the excess upper-state occupation
at the narrowest linewidth is accompanied by a pronounced current
overshoot. The photon heat current exhibits corresponding damped
oscillations [Fig.~\ref{fig:figure3}(c)]. The driving power is positive
and varies less than the heat current [Fig.~\ref{fig:figure3}(d)].
The work gain in panel (a) includes this drive expenditure.

The linewidth that gives the largest departure from its own Markov
reference gives the smallest absolute work at late times in
Fig.~\ref{fig:figure3}(a). Here $\nu_1$ lies above $\omega_b$, and
broadening the resonance over the selected range increases
$\Gamma_{\mathrm{ph}}(\nu_1)$. The resulting stronger coupling to
the dominant channel raises the stationary drain current and the
late-time slope of the work curves. At a given linewidth, by contrast,
the convergence conditions of Sec.~\ref{sec:steady_state} give the
same stationary power in both descriptions. Their work curves approach
the same slope despite the work difference acquired during relaxation.

\begin{figure}[!htbp]
\centering
\includegraphics[width=8.5cm]{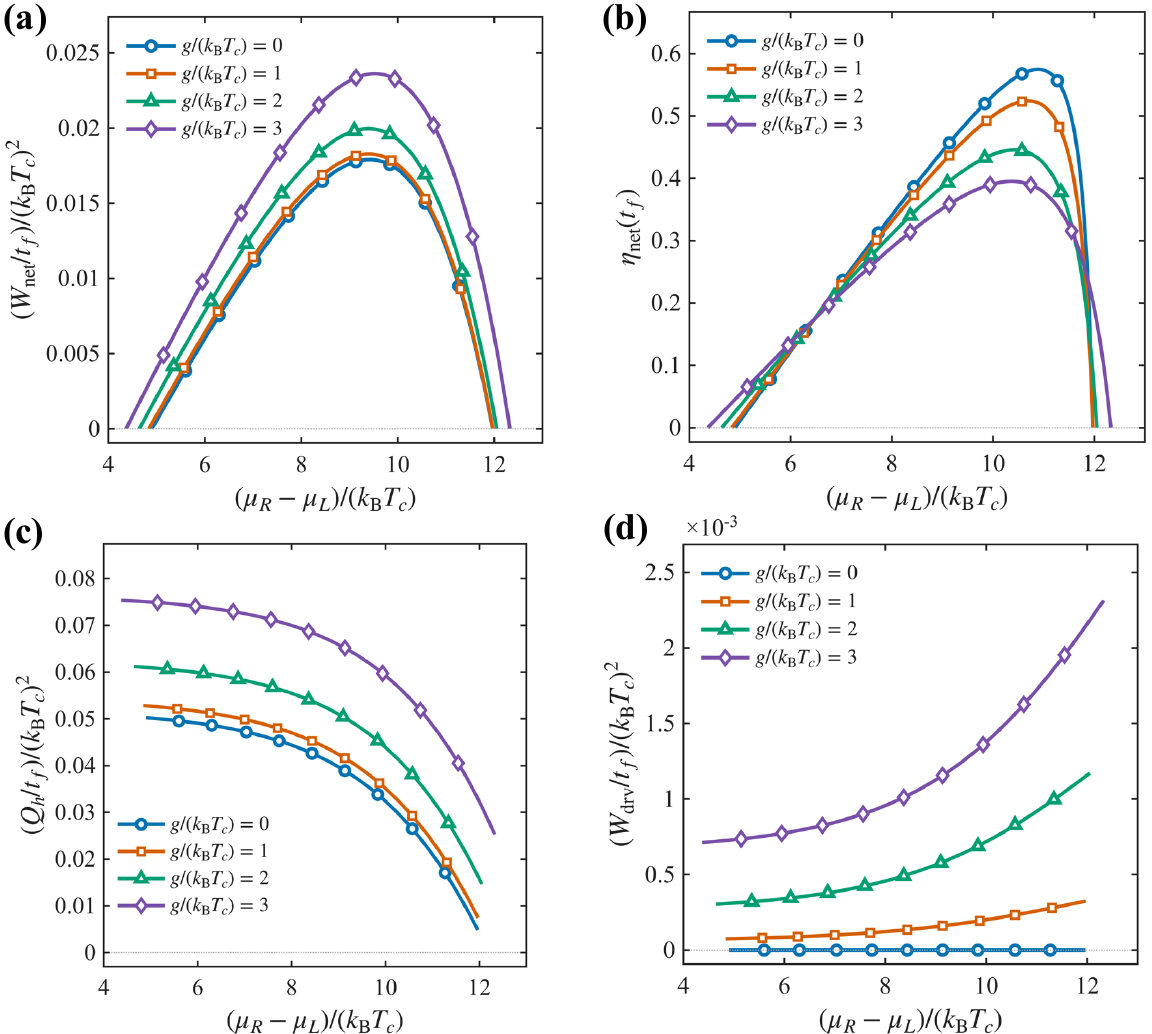}
\caption{
Driving-amplitude dependence of energy conversion with
photon reservoir memory.
(a) Average net output power $W_{\mathrm{net}}(t_f)/t_f$.
(b) Net conversion efficiency $\eta_{\mathrm{net}}(t_f)$.
(c) Average photon heat input $Q_h(t_f)/t_f$.
(d) Average driving power $W_{\mathrm{drv}}(t_f)/t_f$.
All quantities are plotted against the bias $\Delta\mu$.
Blue circles, orange squares, green triangles, and purple
diamonds correspond to $g/(k_{\mathrm B}T_c)=0,1,2,3$,
respectively, at fixed $\Omega=2k_{\mathrm B}T_c$.
The $g=0$ curves provide the undriven reference.
Parameters are $T_h=8T_c$, $\epsilon_L=0$,
$\epsilon_R=14$, $\Gamma_L=\Gamma_R=0.08$,
and, for the Brownian photon spectrum,
$\omega_b=16$, $\kappa=1.2$, and $\Gamma_0=0.008$,
using the units specified in Fig.~\ref{fig:figure2}.
The chemical potentials are
$\mu_L=6k_{\mathrm B}T_c-\Delta\mu/2$ and
$\mu_R=6k_{\mathrm B}T_c+\Delta\mu/2$.
The observation time is $t_f=200/(k_{\mathrm B}T_c)$,
and the conductor is initially empty.
}
\label{fig:figure4}
\end{figure}

\subsection{Floquet control of power and efficiency}
\label{subsec:floquet_parameters}

\begin{figure}[!htbp]
\centering
\includegraphics[width=8.5cm]{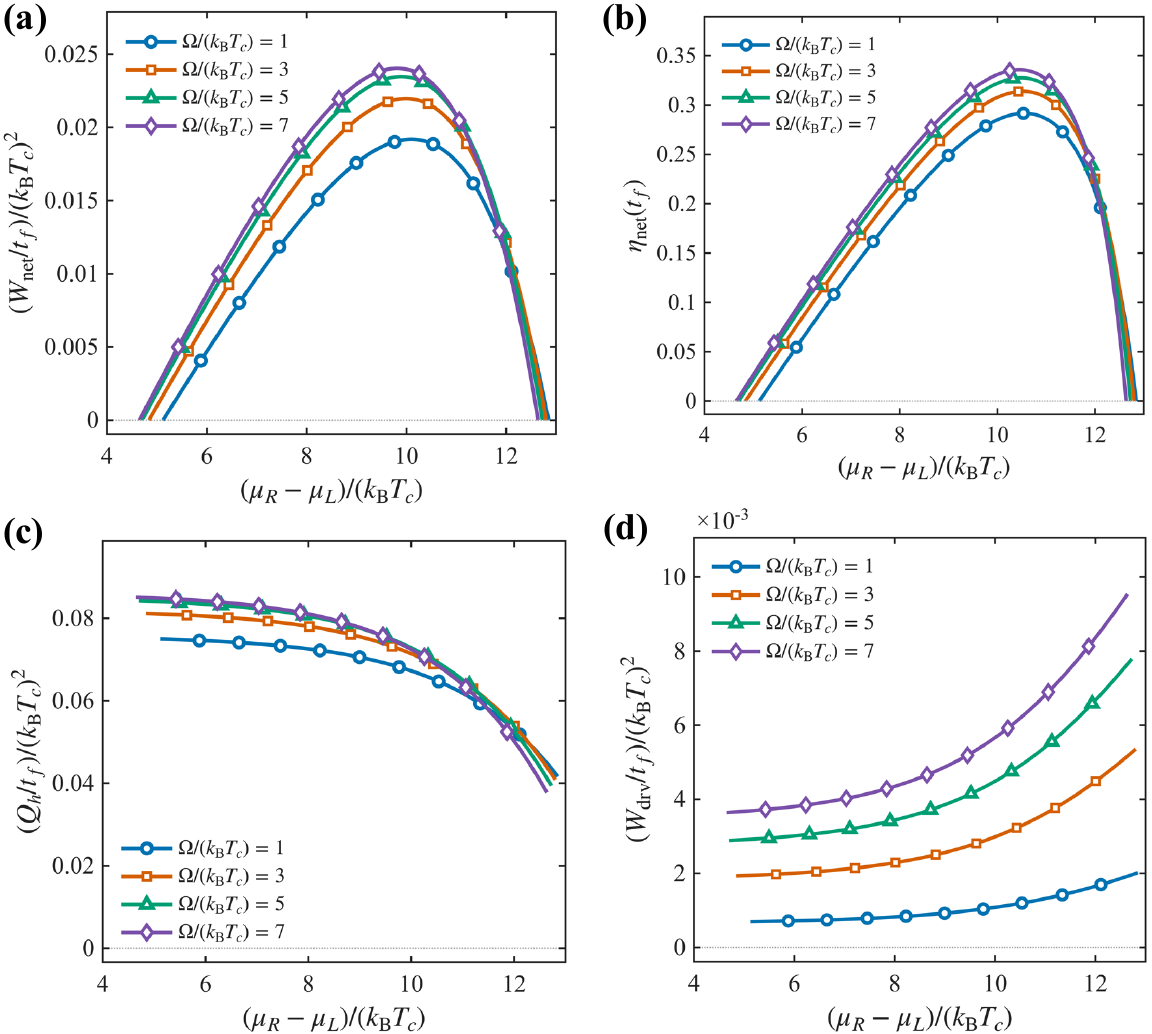}
\caption{
Driving-frequency dependence of energy conversion with
photon reservoir memory.
(a) Average net output power $W_{\mathrm{net}}(t_f)/t_f$.
(b) Net conversion efficiency $\eta_{\mathrm{net}}(t_f)$.
(c) Average photon heat input $Q_h(t_f)/t_f$.
(d) Average driving power $W_{\mathrm{drv}}(t_f)/t_f$.
All quantities are plotted against the bias $\Delta\mu$.
Blue circles, orange squares, green triangles, and purple
diamonds correspond to $\Omega/(k_{\mathrm B}T_c)=1,3,5,7$,
respectively, at fixed $g=4.5k_{\mathrm B}T_c$.
Parameters are $T_h=8T_c$, $\epsilon_L=0$,
$\epsilon_R=14$, $\Gamma_L=\Gamma_R=0.08$,
and, for the Brownian photon spectrum,
$\omega_b=16$, $\kappa=1.2$, and $\Gamma_0=0.008$,
using the units specified in Fig.~\ref{fig:figure2}.
The chemical potentials are
$\mu_L=6k_{\mathrm B}T_c-\Delta\mu/2$ and
$\mu_R=6k_{\mathrm B}T_c+\Delta\mu/2$.
The conductor is initially empty, and the observation time
is fixed at $t_f=200/(k_{\mathrm B}T_c)$ for all frequencies.
}
\label{fig:figure5}
\end{figure}

Figures~\ref{fig:figure4} and \ref{fig:figure5} compare bias scans at
different drive amplitudes and frequencies. Each run starts from an
empty conductor, retains the same thermal photon correlation function,
and lasts until $t_f=200/(k_{\mathrm B}T_c)$. Changing the drive
therefore changes the frequencies and matrix elements with which the
Floquet states sample that reservoir.

At fixed $\Omega$, increasing $g$ increases the Floquet splitting.
In Fig.~\ref{fig:figure4}, the dominant exchange energy $\nu_1$ rises
from $14k_{\mathrm B}T_c$ at $g=0$ to about $15.1k_{\mathrm B}T_c$ at
$g=3k_{\mathrm B}T_c$, approaching the resonance at
$\omega_b=16k_{\mathrm B}T_c$. The resulting increase in spectral
weight outweighs the decreases in $\cos^4(\theta/2)$ and
$n_h(\nu_1)$: the integrated absorption coefficient
$\cos^4(\theta/2)\Gamma_{\mathrm{ph}}(\nu_1)n_h(\nu_1)$ grows.
The shifted electronic exchange energies also change the probabilities
of filling and emptying the Floquet states. The peak mean net power
and the photon heat input both rise [Figs.~\ref{fig:figure4}(a) and
\ref{fig:figure4}(c)].

The efficiency falls because this additional heat yields a less than
proportional increase in net work [Fig.~\ref{fig:figure4}(b)].
At $g=0$, the source and drain each couple to one localized state,
and photon absorption connects the two. This is why the undriven
device already delivers power. Finite $g$ mixes the states, allowing
an electron to pass between the leads through a single Floquet state
without absorbing a photon. At positive bias these paths favor
reverse transfer towards the source. Increasing $g$ also increases
the matrix-element weights for the second photon channel and for
state-preserving photon exchange. The drive expenditure rises
[Fig.~\ref{fig:figure4}(d)], although it remains small compared with
the photon heat input in the power-producing region. Along the
dominant stationary cycle, a source electron enters $|-\rangle$,
absorbs a photon through channel~1, and leaves for the drain from
$|+\rangle$. Its energy gain is $E_{R+}-E_{L-}=\nu_1$, the absorbed
photon energy. The drive thus reshapes this path while supplying no
net work per completed cycle along it.

Frequency tuning acts differently at the positive detuning of
Fig.~\ref{fig:figure5}. At fixed $g$, increasing $\Omega$ increases
the detuning and reduces mixing: $|-\rangle$ couples more selectively
to the source and $|+\rangle$ to the drain. The first photon weight
$\cos^4(\theta/2)$ increases, while $\sin^4(\theta/2)$ decreases.
The two exchange frequencies also move in opposite directions,
since $\partial_\Omega\nu_1=\delta/\omega_0-1<0$ and
$\partial_\Omega\nu_2=\delta/\omega_0+1>0$. Between
$\Omega=k_{\mathrm B}T_c$ and $7k_{\mathrm B}T_c$, $\nu_1$ falls
from about $16.5k_{\mathrm B}T_c$ to $15.8k_{\mathrm B}T_c$,
crossing the photon resonance. The thermal occupation and dominant
matrix-element weight both increase, so the integrated absorption
strength grows across the sampled frequencies even after $\nu_1$
passes the resonance.

Stronger absorption and better contact selectivity are accompanied by
larger maxima of both mean net power and efficiency
[Figs.~\ref{fig:figure5}(a) and \ref{fig:figure5}(b)]. Near the power
peaks the device delivers more net work per unit photon heat even as
the driving cost rises [Figs.~\ref{fig:figure5}(c) and
\ref{fig:figure5}(d)]. The ordering changes near the upper end of the
bias scan: a larger bias increases the work per electron delivered
against the load, but reduces the rate of useful transfer.
Consequently, a frequency that gives a larger peak power can give less
power at a higher load. We next allow the load to vary for each drive
setting.

\subsection{Joint optimization of drive and load}
\label{subsec:joint_optimization}

\begin{figure}[!htbp]

\centering\includegraphics[width=8.5cm]{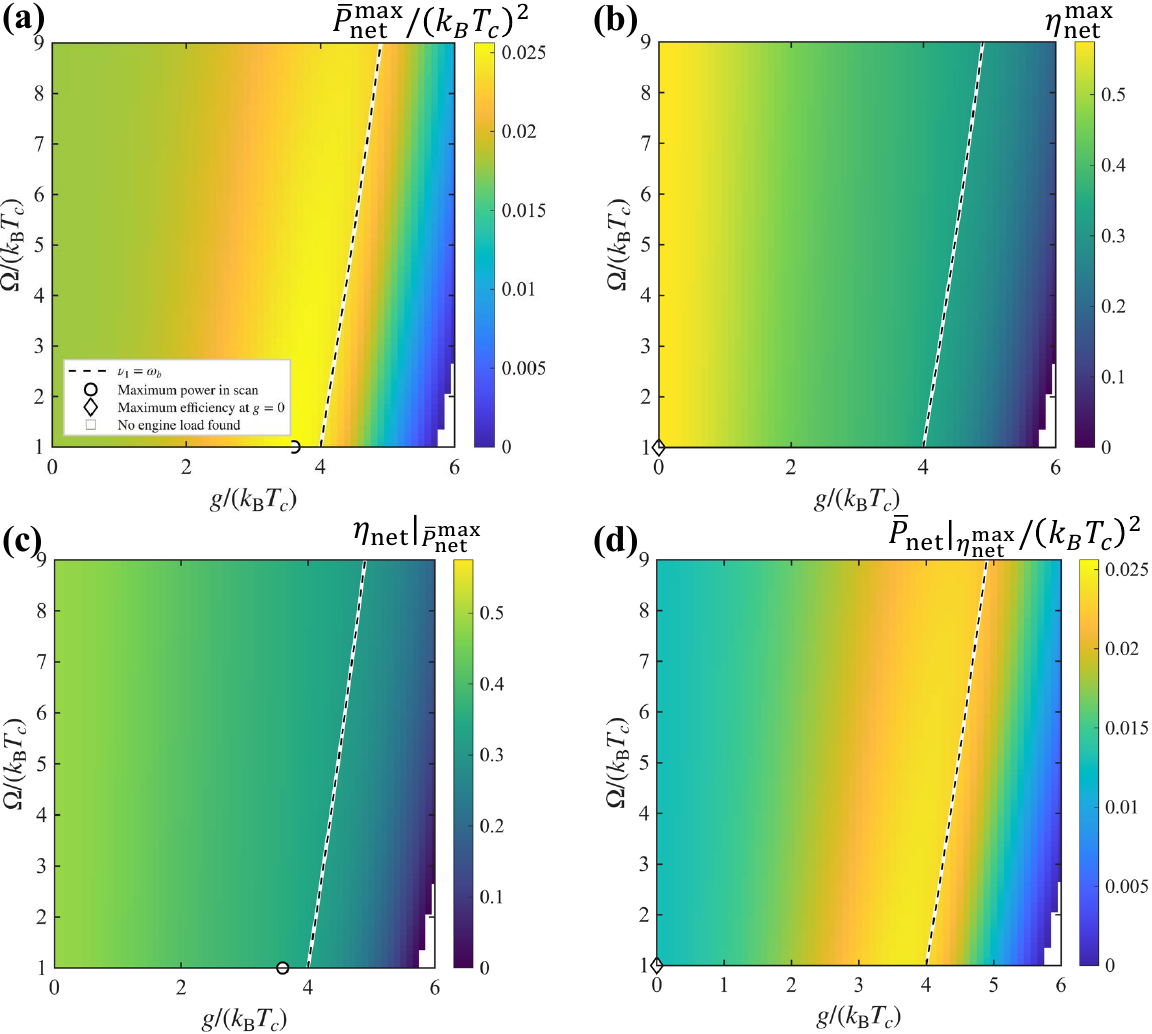}
\caption{
Load-optimized energy conversion under Floquet driving.
Colors show
(a) maximum mean net power,
(b) maximum net efficiency,
(c) efficiency at maximum power, and
(d) mean net power at maximum efficiency,
as functions of $g$ and $\Omega$.
At each $(g,\Omega)$, power and efficiency are optimized
separately over $0\leq\Delta\mu/(k_{\mathrm B}T_c)\leq14$,
with $(\mu_L+\mu_R)/2=6k_{\mathrm B}T_c$.
Allowed operating points satisfy
$Q_h(t_f)>0$, $W_{\mathrm{el}}(t_f)>0$, and
$W_{\mathrm{net}}(t_f)>0$;
white regions have no such points within the searched interval.
Photon memory is retained, and the conductor is initially
empty, with $t_f=200/(k_{\mathrm B}T_c)$.
Parameters are $T_h=8T_c$, $\epsilon_L=0$,
$\epsilon_R=14$, $\Gamma_L=\Gamma_R=0.08$,
and, for the Brownian photon spectrum,
$\Gamma_0=0.008$, $\omega_b=16$, and $\kappa=1.2$,
using the units specified in Fig.~\ref{fig:figure2}.
Dashed curves mark $\nu_1=\omega_b$.
Open circles mark the maximum-power point, and diamonds
mark a representative efficiency maximum at $g=0$.
The white square in the legend denotes regions where
no admissible engine load is found within the scanned
bias range. 
}
\label{fig:figure6}
\end{figure}

At each $(g,\Omega)$ we scan the bias from $0$ to $14k_{\mathrm B}T_c$
at fixed $(\mu_L+\mu_R)/2=6k_{\mathrm B}T_c$. For each bias we evolve
the initially empty conductor to $t_f=200/(k_{\mathrm B}T_c)$ and
integrate the heat currents and power. Among biases with positive
$Q_h$, $W_{\mathrm{el}}$, and $W_{\mathrm{net}}$, we select one that
maximizes mean net power and, independently, one that maximizes
efficiency. Figure~\ref{fig:figure6} shows both optima and the value
of the other observable at each selected bias. White regions contain
no admissible bias in the scan.

The largest power occurs at intermediate $g$
[Fig.~\ref{fig:figure6}(a)]. The high-power region shifts to larger
$g$ as $\Omega$ increases, in the direction of the dashed
$\nu_1=\omega_b$ curve. Its maximum lies on the smaller-amplitude
side of this curve: resonance favors photon absorption, whereas
mixing weakens contact selectivity and increases the drive cost.
The largest efficiency, in contrast, occurs at $g=0$
[Fig.~\ref{fig:figure6}(b)]. Here photon-assisted transport can
deliver work without a drive, and $\Omega$ drops out of the
Hamiltonian. The two one-parameter scans cut through these maps in
different directions. At $\Omega=2k_{\mathrm B}T_c$, increasing $g$ over
the range in Fig.~\ref{fig:figure4} raises the peak power but lowers
the peak efficiency; at $g=4.5k_{\mathrm B}T_c$, the frequency scan
in Fig.~\ref{fig:figure5} raises both.

Panels (c) and (d) of Fig.~\ref{fig:figure6} show the price of changing
the load: panel (c) gives the efficiency at maximum power, and
panel (d) the power at maximum efficiency. Near the high-power region
much of the available output is retained when the bias is selected
for efficiency. Reaching the highest efficiency anywhere in the map,
at $g=0$, gives substantially less power.

\section{Conclusions}
\label{sec:conclusions}

Photon-reservoir memory changes how much work a driven double quantum
dot delivers as transport builds up. For the narrowest photon resonance
studied, the dominant inelastic channel transiently feeds the Floquet
state localized mainly on the drain side. The resulting current
overshoot allows the engine to recover its initial work investment
earlier than the Markov reference at the same spectrum, even though
the population distribution remains farther from stationarity over
the later part of the relaxation interval. The largest gain relative
to the Markov reference occurs for a different linewidth from the
largest absolute output: broadening the off-resonant photon peak
increases the spectral weight available for useful transfer.

This distinction between startup work and stationary power follows
from the structure of the population equation. If the populations
converge to a unique stationary state and the population and
energy-current kernels are integrable, their integrals fix the same
stationary currents in both descriptions. The relaxation poles,
however, depend on the kernels away from zero Laplace frequency.
A transient excess of net power can thus leave a difference in
accumulated work even after the powers have approached the same value.

The drive controls which part of the photon spectrum the electrons
sample and how selectively the source and drain couple to each
Floquet state. In the amplitude scan, stronger driving raises the
maximum mean net power at the expense of efficiency; in the frequency
scan, tuning the dominant transition near the photon resonance can
increase both. After optimizing the bias for each objective, the
largest mean net power in the parameter range studied occurs at
finite driving amplitude, while the undriven engine has the highest
efficiency. An extension to electronic reservoirs with memory would
allow one to ask how a delay in charge injection or extraction
competes with the delayed interdot transfer studied here.

\section*{Data availability}
The numerical results in Figs.~\ref{fig:figure2}--\ref{fig:figure6}
can be reproduced with the MATLAB scripts available on
Zenodo~\cite{LuWang2026Code}.

\section*{Acknowledgments}
We acknowledge support from the National Natural Science Foundation of China (Grant Nos. 12305050 and 12674313), the Natural Science Foundation of Jiangsu Higher Education Institutions of China (Grant No. 23KJB140017), and the Zhejiang Provincial Natural Science Foundation of China under Grant No. LZ25A050001.

\appendix

\section{Floquet transformation and coupling operators}
\label{app:floquet}

The isolated driven system fixes the Floquet states and exchange
frequencies used in both the memory equation and its Markov reference.

For the driving convention in
Eq.~\eqref{eq:driven_dqd_hamiltonian}, we use
$R(t)=e^{i\Omega t d_R^\dagger d_R}$ and write
$|\psi(t)\rangle=R(t)|\widetilde\psi(t)\rangle$.
The identities
$R^\dagger d_LR=d_L$ and
$R^\dagger d_RR=e^{i\Omega t}d_R$
remove the time dependence of the interdot coupling.
The transformed Hamiltonian is
\begin{equation}
\begin{aligned}
H_F
&=R^\dagger H_SR-iR^\dagger\dot R\\
&=\epsilon_L d_L^\dagger d_L
+(\epsilon_R+\Omega)d_R^\dagger d_R
+g(d_R^\dagger d_L+d_L^\dagger d_R).
\end{aligned}
\label{eq:app_floquet_hamiltonian}
\end{equation}
In particular,
$-iR^\dagger\dot R=\Omega d_R^\dagger d_R$,
which fixes the sign of the energy shift.
Since $R(0)=1$ and $R(t+2\pi/\Omega)=R(t)$, the exact system
propagator is $U_S(t)=R(t)e^{-iH_Ft}$.

Diagonalizing the occupied subspace gives
\(|+\rangle=\sin(\theta/2)|L\rangle+\cos(\theta/2)|R\rangle\)
and
\(|-\rangle=\cos(\theta/2)|L\rangle-\sin(\theta/2)|R\rangle\).
Here \(\theta\in[0,\pi]\) is defined by
\(\cos\theta=\delta/\omega_0\) and
\(\sin\theta=2g/\omega_0\), so that
\[
\sin^2(\theta/2)=\frac{1-\delta/\omega_0}{2},\qquad
\cos^2(\theta/2)=\frac{1+\delta/\omega_0}{2},
\]
with
\(\delta=\epsilon_R-\epsilon_L+\Omega\) and
\(\omega_0=\sqrt{\delta^2+4g^2}>0\).
The eigenvalues are
\(\varepsilon_\pm
=(\epsilon_L+\epsilon_R+\Omega\pm\omega_0)/2\).
The empty state has \(\varepsilon_0=0\).
Thus,
\(|\psi_r(t)\rangle
=e^{-i\varepsilon_r t}|u_r(t)\rangle\),
where \(|u_r(t)\rangle=R(t)|r\rangle\) for \(r=0,+,-\).
We use these quasienergy representatives throughout, without folding
them into a single Floquet zone.

For a system operator \(X\), the interaction picture gives
\(X_I(t)=e^{iH_Ft}R^\dagger(t)XR(t)e^{-iH_Ft}\).
Using the eigenstates above, the electronic annihilation operators
become
\begin{widetext}
\begin{subequations}
\label{eq:app_electron_decomposition}
\begin{align}
&d_{L,I}(t)
=
\sin(\theta/2)\, e^{-i\varepsilon_+t}|0\rangle\langle+|
+\cos(\theta/2)\, e^{-i\varepsilon_-t}|0\rangle\langle-| ,
\\
&d_{R,I}(t)
=
\cos(\theta/2)\, e^{-i(\varepsilon_+-\Omega)t}|0\rangle\langle+|
-\sin(\theta/2)\, e^{-i(\varepsilon_--\Omega)t}|0\rangle\langle-| .
\end{align}
\end{subequations}
\end{widetext}
These expressions identify the components
\(A_{\alpha r}=v_{\alpha r}|0\rangle\langle r|\), with
\(v_{L+}=\sin(\theta/2)\),
\(v_{L-}=\cos(\theta/2)\),
\(v_{R+}=\cos(\theta/2)\), and
\(v_{R-}=-\sin(\theta/2)\).
Their frequencies are
\(E_{Lr}=\varepsilon_r\) and
\(E_{Rr}=\varepsilon_r-\Omega\).
The shift in the right-lead frequencies follows directly from the
phase of \(R^\dagger d_RR\).
In the resolved Markov reference, these frequencies specify the
energies of the exchanged electrons.

For the photon coupling
\(S=d_L^\dagger d_R+d_R^\dagger d_L\), the same rotation gives
\(R^\dagger SR
=e^{i\Omega t}|L\rangle\langle R|+\mathrm{H.c.}\)
The inverse basis transformation is
\(|L\rangle=\sin(\theta/2)|+\rangle+\cos(\theta/2)|-\rangle\)
and
\(|R\rangle=\cos(\theta/2)|+\rangle-\sin(\theta/2)|-\rangle\).
Under evolution generated by \(H_F\), the diagonal projectors remain
unchanged, whereas \(|-\rangle\langle+|\) acquires the phase
\(e^{-i\omega_0t}\).
Combining these phases yields
\begin{equation}
\begin{aligned}
S_I(t)
={}&\sin(\theta/2)\cos(\theta/2)
\bigl(|+\rangle\langle+|
-|-\rangle\langle-|\bigr)e^{-i\Omega t}\\
&+\cos^2(\theta/2)|-\rangle\langle+|\,
e^{-i(\omega_0-\Omega)t}\\
&-\sin^2(\theta/2)|-\rangle\langle+|\,
e^{-i(\omega_0+\Omega)t}
+\mathrm{H.c.}
\end{aligned}
\label{eq:app_photon_decomposition}
\end{equation}
The three terms preceding the Hermitian conjugate define the operator
amplitudes \(A_0\), \(A_1\), and \(A_2\), with frequencies
\(\nu_0=\Omega\), \(\nu_1=\omega_0-\Omega\), and
\(\nu_2=\omega_0+\Omega\), respectively.
Equivalently,
\(S_I(t)=\sum_{j=0}^{2}
(A_j e^{-i\nu_jt}+A_j^\dagger e^{i\nu_jt})\).
This decomposition is exact for the specified drive and requires no
truncation of Floquet harmonics.

The operators \(A_1\) and \(A_2\) both connect \(|+\rangle\) to
\(|-\rangle\), but their frequencies differ by \(2\Omega\).
In the resolved Markov reference, a forward event transfers energy
\(\nu_j\) into the photon reservoir.
Thus, when \(\omega_0<\Omega\), the \(A_1\) channel lowers the quasienergy
while absorbing energy from the reservoir.
The diagonal component \(A_0\) instead exchanges energy \(\pm\Omega\)
without changing the occupied Floquet state.
Its two projectors must be retained within the same coupling operator.

The frequency decomposition also determines how degenerate components
enter a secular master equation.
Components with the same signed frequency must be combined before
constructing a dissipator~\cite{breuer02,Szczygielski2014Floquet}.
In the Markov reference, the resulting photon jump is
\begin{equation}
L_{\mathrm{ph},\omega}
=
\sqrt{\gamma_{\mathrm{ph}}(\omega)}
\left(
\sum_{j:\,\nu_j=\omega}A_j
+
\sum_{j:\,-\nu_j=\omega}A_j^\dagger
\right),
\label{eq:app_grouped_photon_jump}
\end{equation}
where \(\omega\) runs over the distinct signed frequencies.
For example, \(\omega_0=\Omega\) gives the zero-frequency component
\(A_1+A_1^\dagger\), provided the corresponding reservoir coefficient
is well defined.
At \(\omega_0=2\Omega\), the component at frequency \(\Omega\) is
\(A_0+A_1\).
Distinct components can be treated independently only when their
frequency separations are large compared with the dissipative rates.
Otherwise, their interference terms must be retained, and population
closure requires a separate check~\cite{HoneKetzmerickKohn2009}.

The energy assignments can also be checked directly from the Floquet
modes.
If
\(\langle u_i(t)|X|u_j(t)\rangle
=\sum_m X_{ij}^{(m)}e^{-im\Omega t}\),
then the component proportional to \(|i\rangle\langle j|\) oscillates at
\begin{equation}
\omega_{ij}^{(m)}
=
\varepsilon_j-\varepsilon_i+m\Omega.
\label{eq:app_general_exchange_frequency}
\end{equation}
Electronic extraction has \(m=0\) for the left lead and \(m=-1\) for the
right lead.
The photon components \(A_1\) and \(A_2\) have \(m=-1\) and \(m=1\),
respectively, while \(A_0\) has equal initial and final quasienergies
and \(m=1\).
These assignments reproduce all frequencies above.
Changing a quasienergy representative shifts the associated harmonic
index so that \(\omega_{ij}^{(m)}\) remains invariant~\cite{Sambe1973,Kohler2005,Donvil2018FloquetThermodynamics}.

As a limiting check, for \(g\to0\) away from degeneracies, the occupied
states become localized.
The surviving electronic frequencies recover \(\epsilon_L\) and
\(\epsilon_R\), the diagonal photon component vanishes, and photon
absorption and emission involve the bare gap
\(|\epsilon_R-\epsilon_L|\).

These operator decompositions enter the two-time kernels in
Appendix~\ref{app:nonmarkov_derivation}, which contain products
of Floquet components and integrals over reservoir frequencies.
After the Markov and secular reductions, the resolved channels
describe independent jumps at definite exchange energies.

\section{Derivation of the master equation with reservoir memory}
\label{app:nonmarkov_derivation}

We treat the periodic system evolution exactly and expand to
second order in the system--reservoir couplings. We then take
the Markov limit for the electronic leads while retaining the
photon memory integral.

We first use the Floquet transformation obtained in
Appendix~\ref{app:floquet}, with
$R(t)=\exp(i\Omega t d_R^\dagger d_R)$ and
$U_S(t)=R(t)e^{-iH_Ft}$.
The rotating-frame Hamiltonian $H_F$ is time independent, with
$H_F|r\rangle=\varepsilon_r|r\rangle$ for $r=\pm$ and
$H_F|0\rangle=0$.
The reduced states in the rotating and interaction pictures are
related by
\begin{equation}
\begin{aligned}
\widetilde\rho(t)&=R^\dagger(t)\rho(t)R(t),\\
\rho_I(t)&=e^{iH_Ft}\widetilde\rho(t)e^{-iH_Ft}.
\end{aligned}
\label{eq:app_picture_relations}
\end{equation}
Here $\rho_I(t)=U_S^\dagger(t)\rho(t)U_S(t)$ is the interaction-picture
reduced state. We derive the reservoir contributions in this picture
and give the resulting equation in the rotating frame.

The total interaction-picture evolution is generated by
$V_I(t)=\sum_{\alpha=L,R}V_{\alpha,I}(t)+V_{\mathrm{ph},I}(t)$,
where the transformation of the reservoir operators is generated by
$H_B=H_L+H_R+H_{\mathrm{ph}}$.
We assume an initially factorized state
$\varrho_I(0)=\rho_I(0)\otimes\rho_B$, with
$\rho_B=\rho_L\otimes\rho_R\otimes\rho_h$.
Here $\varrho_I$ is the total density matrix, whereas
$\rho_I=\operatorname{Tr}_B\varrho_I$ is the reduced density matrix.
The normalized reservoir states are
$\rho_\alpha\propto e^{-(H_\alpha-\mu_\alpha N_\alpha)/T_c}$ and
$\rho_h\propto e^{-H_{\mathrm{ph}}/T_h}$, where
$N_\alpha=\sum_k c_{\alpha k}^\dagger c_{\alpha k}$.
They are stationary under $H_B$, and all reservoir operators appearing
linearly in the interactions have zero thermal mean.

Starting from
$\dot\varrho_I(t)=-i[V_I(t),\varrho_I(t)]$, we integrate once and
substitute the result back into the equation of motion. Taking the
reservoir trace gives
\begin{equation}
\dot\rho_I(t)
=-\int_0^t dt'\,
\operatorname{Tr}_B
\big[V_I(t),[V_I(t'),\varrho_I(t')]\big].
\label{eq:app_exact_reduced_identity}
\end{equation}
The first-order term vanishes for the specified initial state and
zero reservoir means; Eq.~\eqref{eq:app_exact_reduced_identity} is
otherwise exact. To close it at second order, we replace
$\varrho_I(t')$ inside the integral by
$\rho_I(t')\otimes\rho_B$.
This Born approximation retains equilibrium reservoir correlations
and dependence on the earlier reduced state, without assuming that
the exact total state remains factorized.

We introduce a memory kernel for each reservoir,
\begin{equation}
\mathcal K_b(t,t')X
=-\operatorname{Tr}_B
\big[V_{b,I}(t),[V_{b,I}(t'),X\otimes\rho_B]\big],
\label{eq:app_memory_kernel_definition}
\end{equation}
where $b=L,R,\mathrm{ph}$ and $X$ is a system operator.
Cross terms between different reservoirs vanish because their states
are independent and their coupling operators have zero mean.
The second-order equation therefore takes the form
\begin{equation}
\dot\rho_I(t)
=\sum_{b=L,R,\mathrm{ph}}\int_0^t dt'\,
\mathcal K_b(t,t')\rho_I(t').
\label{eq:app_born_memory_equation}
\end{equation}
This is the second-order time-convolution form of the
Nakajima--Zwanzig construction~\cite{Nakajima1958,Zwanzig1960,breuer02}.
Each kernel acts on the system state at the earlier time: we have
neither replaced $\rho_I(t')$ by $\rho_I(t)$ nor extended the
time integral to infinity.

Equation~\eqref{eq:app_picture_relations} also fixes how each memory
kernel transforms to the rotating frame,
\begin{equation}
\widetilde{\mathcal K}_b(t,t')X
=
e^{-iH_Ft}
\mathcal K_b(t,t')
\big[e^{iH_Ft'}Xe^{-iH_Ft'}\big]
e^{iH_Ft}.
\label{eq:app_rotating_memory_kernel}
\end{equation}
The inner transformation acts at the earlier time $t'$ and the
outer one at the observation time $t$.

We next reduce the electronic contribution to the Liouvillian used
in the main text. For lead $\alpha$,
\begin{equation}
V_{\alpha,I}(t)
=d_{\alpha,I}^\dagger(t)\otimes F_\alpha(t)
+d_{\alpha,I}(t)\otimes F_\alpha^\dagger(t),
\label{eq:app_electronic_interaction}
\end{equation}
where
$F_\alpha(t)=\sum_k t_{\alpha k}c_{\alpha k}e^{-i\varepsilon_{\alpha k}t}$
and $d_{\alpha,I}(t)=U_S^\dagger(t)d_\alpha U_S(t)$.
A fixed ordering with system modes preceding reservoir modes is
understood in this tensor-product representation; projecting onto the
empty and singly occupied states gives
Eq.~\eqref{eq:app_electronic_interaction}.

As derived in Appendix~\ref{app:floquet}, the electronic
coupling operator has the exact Floquet decomposition
$d_{\alpha,I}(t)=\sum_{r=\pm}A_{\alpha r}e^{-iE_{\alpha r}t}$,
where $A_{\alpha r}=v_{\alpha r}|0\rangle\langle r|$.
The exchange energies are $E_{Lr}=\varepsilon_r$ and
$E_{Rr}=\varepsilon_r-\Omega$, with amplitudes
$v_{L+}=\sin(\theta/2)$, $v_{L-}=\cos(\theta/2)$,
$v_{R+}=\cos(\theta/2)$, and $v_{R-}=-\sin(\theta/2)$.
The electronic occupations are evaluated at these physical exchange
energies, including the sideband shift induced by the drive.

For the thermal electronic state,
$\langle c_{\alpha k}^\dagger c_{\alpha l}\rangle_\alpha
=\delta_{kl}f_\alpha(\varepsilon_{\alpha k})$ and
$\langle c_{\alpha k}c_{\alpha l}^\dagger\rangle_\alpha
=\delta_{kl}[1-f_\alpha(\varepsilon_{\alpha k})]$;
the anomalous averages vanish.
With $f_\alpha(E)=[e^{(E-\mu_\alpha)/T_c}+1]^{-1}$, the two
nonzero correlations are
\begin{subequations}
\label{eq:app_electronic_correlations}
\begin{align}
C_\alpha^{\mathrm{out}}(\tau)
&=\langle F_\alpha(\tau)F_\alpha^\dagger(0)\rangle_\alpha
\nonumber\\
&=\int_{-\infty}^{\infty}\frac{dE}{2\pi}\,
\Gamma_\alpha(E)[1-f_\alpha(E)]e^{-iE\tau},
\label{eq:app_electronic_out_correlation}\\
C_\alpha^{\mathrm{in}}(\tau)
&=\langle F_\alpha^\dagger(\tau)F_\alpha(0)\rangle_\alpha
\nonumber\\
&=\int_{-\infty}^{\infty}\frac{dE}{2\pi}\,
\Gamma_\alpha(E)f_\alpha(E)e^{iE\tau},
\label{eq:app_electronic_in_correlation}
\end{align}
\end{subequations}
where $\Gamma_\alpha(E)=2\pi\sum_k|t_{\alpha k}|^2
\delta(E-\varepsilon_{\alpha k})$.
Both correlations satisfy
$C_\alpha^{\mathrm{in,out}}(-\tau)
=[C_\alpha^{\mathrm{in,out}}(\tau)]^*$.
Substitution into Eq.~\eqref{eq:app_memory_kernel_definition}, with
$\tau=t-t'$, yields
\begin{equation}
\begin{aligned}
\mathcal K_\alpha(t,t')X
={}&-C_\alpha^{\mathrm{out}}(\tau)
\big[d_{\alpha,I}^\dagger(t),d_{\alpha,I}(t')X\big]\\
&-C_\alpha^{\mathrm{out}}(-\tau)
\big[Xd_{\alpha,I}^\dagger(t'),d_{\alpha,I}(t)\big]\\
&-C_\alpha^{\mathrm{in}}(\tau)
\big[d_{\alpha,I}(t),d_{\alpha,I}^\dagger(t')X\big]\\
&-C_\alpha^{\mathrm{in}}(-\tau)
\big[Xd_{\alpha,I}(t'),d_{\alpha,I}^\dagger(t)\big].
\end{aligned}
\label{eq:app_electronic_memory_kernel}
\end{equation}
The $f_\alpha$ terms describe injection, and the $1-f_\alpha$
terms describe extraction. Their conjugate partners follow from the
opposite reservoir orderings in the double commutator.

We next assume that the electronic correlations decay before the
interaction-picture state changes appreciably, including changes
induced by the photon reservoir. Beyond the short electronic
correlation transient, this permits
\begin{equation}
\int_0^t dt'\,\mathcal K_\alpha(t,t')\rho_I(t')
\simeq
\int_0^\infty d\tau\,\mathcal K_\alpha(t,t-\tau)\rho_I(t).
\label{eq:app_electronic_markov_reduction}
\end{equation}
This approximation applies only to the electronic terms and requires
more than a wide-band tunneling spectrum: the energy-dependent Fermi
factors also determine the correlation decay.

Inserting the Floquet decomposition
$d_{\alpha,I}(t)=\sum_{r=\pm}A_{\alpha r}e^{-iE_{\alpha r}t}$
into the electronic time-local contribution produces
diagonal terms and cross terms oscillating at
$\pm(E_{\alpha+}-E_{\alpha-})=\pm\omega_0$.
When $\omega_0\gg\Gamma_{\mathrm{rel}}$, these cross terms average
out on the relaxation timescale. Here $\Gamma_{\mathrm{rel}}$
includes dissipation from all reservoirs. The dissipative
coefficients are
\begin{subequations}
\label{eq:app_electronic_markov_coefficients}
\begin{align}
&2\operatorname{Re}\int_0^\infty d\tau\,
C_\alpha^{\mathrm{in}}(\tau)e^{-iE_{\alpha r}\tau}
=\Gamma_\alpha(E_{\alpha r})f_\alpha(E_{\alpha r}),
\label{eq:app_electronic_in_coefficient}\\
&2\operatorname{Re}\int_0^\infty d\tau\,
C_\alpha^{\mathrm{out}}(\tau)e^{iE_{\alpha r}\tau}
=\Gamma_\alpha(E_{\alpha r})[1-f_\alpha(E_{\alpha r})].
\label{eq:app_electronic_out_coefficient}
\end{align}
\end{subequations}
They follow from
$\operatorname{Re}\int_0^\infty d\tau\,e^{i(E-E')\tau}
=\pi\delta(E-E')$.
The opposite phase signs reflect the definitions of the injection
and extraction correlations and select the same exchange energy.

Combining each ordered term with its conjugate gives
\begin{equation}
\mathcal L_{\alpha,I}X
=\sum_{r=\pm}
\left(\mathcal D[L_{\alpha r}^{\mathrm{in}}]
+\mathcal D[L_{\alpha r}^{\mathrm{out}}]\right)X,
\label{eq:app_electronic_markov_liouvillian}
\end{equation}
where $\mathcal D[L]X=LXL^\dagger-\{L^\dagger L,X\}/2$ and
\begin{subequations}
\label{eq:app_electronic_markov_jumps}
\begin{align}
L_{\alpha r}^{\mathrm{in}}
&=\sqrt{\Gamma_\alpha(E_{\alpha r})f_\alpha(E_{\alpha r})}
\,A_{\alpha r}^\dagger,
\label{eq:app_electronic_markov_in_jump}\\
L_{\alpha r}^{\mathrm{out}}
&=\sqrt{\Gamma_\alpha(E_{\alpha r})[1-f_\alpha(E_{\alpha r})]}
\,A_{\alpha r}.
\label{eq:app_electronic_markov_out_jump}
\end{align}
\end{subequations}
The mixing amplitudes are already included in $A_{\alpha r}$, so
the population rates contain $|v_{\alpha r}|^2$.
For each supported channel, the injection-to-extraction rate ratio is
$e^{-(E_{\alpha r}-\mu_\alpha)/T_c}$.
The wide-band approximation sets
$\Gamma_\alpha(E_{\alpha r})=\Gamma_\alpha$ without removing the
energy dependence of the Fermi functions.
After secularization, the phase of each jump cancels because
$\mathcal D[e^{i\phi}L]=\mathcal D[L]$.
The electronic Liouvillian therefore has no explicit time dependence
in this interaction picture.

We now evaluate the photon contribution without making
the Markov approximation.
Writing $S=d_L^\dagger d_R+d_R^\dagger d_L$, the
interaction-picture coupling is
$V_{\mathrm{ph},I}(t)=S_I(t)\otimes B_{\mathrm{ph}}(t)$,
where $S_I(t)=U_S^\dagger(t)S U_S(t)$ and
$B_{\mathrm{ph}}(t)=\sum_q\lambda_q
(a_qe^{-i\omega_qt}+a_q^\dagger e^{i\omega_qt})$.
The Floquet decomposition of $S_I(t)$ is given in
Appendix~\ref{app:floquet}; the kernel below retains all its
frequency components.

The thermal contractions
$\langle a_q^\dagger a_{q'}\rangle_h=\delta_{qq'}n_h(\omega_q)$
and
$\langle a_q a_{q'}^\dagger\rangle_h
=\delta_{qq'}[n_h(\omega_q)+1]$
give the equilibrium correlation
\begin{equation}
\begin{aligned}
&C_{\mathrm{ph}}(\tau)
=\langle B_{\mathrm{ph}}(\tau)B_{\mathrm{ph}}(0)\rangle_h\\
&\quad=\int_0^\infty\frac{d\omega}{2\pi}\,
\Gamma_{\mathrm{ph}}(\omega)
\Big\{[n_h(\omega)+1]e^{-i\omega\tau}
+n_h(\omega)e^{i\omega\tau}\Big\}.
\end{aligned}
\label{eq:app_photon_correlation}
\end{equation}
Here $n_h(\omega)=[e^{\omega/T_h}-1]^{-1}$ and
$\Gamma_{\mathrm{ph}}(\omega)=2\pi\sum_q\lambda_q^2
\delta(\omega-\omega_q)$ for $\omega>0$.
We assume that the spectrum makes this correlation well defined.
It obeys $C_{\mathrm{ph}}(-\tau)=C_{\mathrm{ph}}^*(\tau)$.

Evaluating Eq.~\eqref{eq:app_memory_kernel_definition} gives
\begin{equation}
\begin{aligned}
\mathcal K_{\mathrm{ph}}(t,t')X
={}&-C_{\mathrm{ph}}(\tau)
\big[S_I(t),S_I(t')X\big]\\
&-C_{\mathrm{ph}}(-\tau)
\big[XS_I(t'),S_I(t)\big],
\end{aligned}
\label{eq:app_photon_memory_kernel}
\end{equation}

Combining the electronic and photon contributions gives
\begin{equation}
\dot\rho_I(t)
=\sum_{\alpha=L,R}\mathcal L_{\alpha,I}\rho_I(t)
+\int_0^t dt'\,
\mathcal K_{\mathrm{ph}}(t,t')\rho_I(t').
\label{eq:app_electronic_markov_photon_memory}
\end{equation}
Using Eq.~\eqref{eq:app_picture_relations}, we obtain the
rotating-frame equation,
\begin{equation}
\begin{aligned}
\dot{\widetilde\rho}(t)
={}&-i[H_F,\widetilde\rho(t)]
+\sum_{\alpha=L,R}\mathcal L_\alpha\widetilde\rho(t)\\
&+\int_0^t dt'\,
\widetilde{\mathcal K}_{\mathrm{ph}}(t,t')
\widetilde\rho(t').
\end{aligned}
\label{eq:app_rotating_memory_equation}
\end{equation}
Here $\widetilde{\mathcal K}_{\mathrm{ph}}$ is fixed by
Eq.~\eqref{eq:app_rotating_memory_kernel}.
The electronic superoperator $\mathcal L_\alpha$ has exactly the
form in Eq.~\eqref{eq:app_electronic_markov_liouvillian}, because
each $A_{\alpha r}$ acquires only a phase under evolution generated
by $H_F$ and this phase cancels in its dissipator.

Equations~\eqref{eq:app_electronic_markov_liouvillian},
\eqref{eq:app_photon_memory_kernel}, and
\eqref{eq:app_rotating_memory_equation} specify the reduced
density-matrix dynamics to second order in the Born expansion, with
Markov and secular reductions applied only to the electronic terms.
Trace conservation follows from the electronic dissipators and the
commutator structure of the photon kernel. The photon contribution
still couples Floquet populations and coherences, so population
closure requires an additional secular reduction.

To obtain closed population dynamics, we take diagonal matrix elements
of Eq.~\eqref{eq:app_electronic_markov_photon_memory} in the Floquet
basis and secularly average the photon contribution. We assume that
the distinct signed frequencies $\{\pm\nu_0,\pm\nu_1,\pm\nu_2\}$
are resolved on the dissipative evolution timescale. This averaging
decouples populations from coherences while retaining photon memory
and applies on timescales long compared with the inverse frequency
separations. Coincident components require the grouped operators
discussed in Appendix~\ref{app:floquet} and are excluded below.

The populations are
$p_r(t)=\langle r|\rho_I(t)|r\rangle
=\langle r|\widetilde\rho(t)|r\rangle$
for $r=0,\pm$.
The two state-changing photon channels contribute
the memory kernels
\begin{subequations}
\label{eq:app_photon_population_kernels}
\begin{align}
&k_1^d(\tau)
=
2\cos^4\!\left(\frac{\theta}{2}\right)
\operatorname{Re}
\left[C_{\mathrm{ph}}(\tau)e^{i\nu_1\tau}\right],
\label{eq:app_downward_memory_kernel}\\
&k_1^u(\tau)
=
2\cos^4\!\left(\frac{\theta}{2}\right)
\operatorname{Re}
\left[C_{\mathrm{ph}}(\tau)e^{-i\nu_1\tau}\right],
\label{eq:app_upward_memory_kernel}\\
&k_2^d(\tau)
=
2\sin^4\!\left(\frac{\theta}{2}\right)
\operatorname{Re}
\left[C_{\mathrm{ph}}(\tau)e^{i\nu_2\tau}\right],
\label{eq:app_second_downward_memory_kernel}\\
&k_2^u(\tau)
=
2\sin^4\!\left(\frac{\theta}{2}\right)
\operatorname{Re}
\left[C_{\mathrm{ph}}(\tau)e^{-i\nu_2\tau}\right].
\label{eq:app_second_upward_memory_kernel}
\end{align}
\end{subequations}
Here $d$ and $u$ label the transitions $+\to-$ and $-\to+$,
respectively; they do not specify the direction of photon energy
transfer.
The kernels retain the full reservoir correlation
function and need not be nonnegative at every delay.

The net population-transfer flux through photon
channel $j=1,2$ is
\begin{equation}
F_j(t)
=
\int_0^t d\tau\,
\left[
k_j^d(\tau)p_+(t-\tau)
-
k_j^u(\tau)p_-(t-\tau)
\right].
\label{eq:app_photon_transition_flux}
\end{equation}
Positive $F_j(t)$ corresponds to net transfer
from $|+\rangle$ to $|-\rangle$.
Combining these photon contributions with electronic
injection and extraction gives
\begin{widetext}
\begin{subequations}
\label{eq:app_population_memory_equations}
\begin{align}
&\dot p_0(t)
=
\sum_{\alpha=L,R}\sum_{r=\pm}
\Gamma_\alpha(E_{\alpha r})|v_{\alpha r}|^2
\left\{
[1-f_\alpha(E_{\alpha r})]p_r(t)
-
f_\alpha(E_{\alpha r})p_0(t)
\right\},
\label{eq:app_empty_population_memory}\\
&\dot p_+(t)
=
\sum_{\alpha=L,R}
\Gamma_\alpha(E_{\alpha+})|v_{\alpha+}|^2
\left\{
f_\alpha(E_{\alpha+})p_0(t)
-
[1-f_\alpha(E_{\alpha+})]p_+(t)
\right\}
-
\sum_{j=1,2}F_j(t),
\label{eq:app_plus_population_memory}\\
&\dot p_-(t)
=
\sum_{\alpha=L,R}
\Gamma_\alpha(E_{\alpha-})|v_{\alpha-}|^2
\left\{
f_\alpha(E_{\alpha-})p_0(t)
-
[1-f_\alpha(E_{\alpha-})]p_-(t)
\right\}
+
\sum_{j=1,2}F_j(t).
\label{eq:app_minus_population_memory}
\end{align}
\end{subequations}
\end{widetext}
The electronic terms depend on the current
populations, whereas the photon fluxes depend
on their history.
Each transfer enters the equations for the initial and final states
with opposite signs, ensuring
$\dot p_0+\dot p_++\dot p_-=0$.
In the wide-band approximation,
$\Gamma_\alpha(E_{\alpha r})=\Gamma_\alpha$.

The state-preserving photon component $A_0$
is diagonal in the Floquet basis.
Its gain and loss contributions cancel in each
population equation, although it still contributes
to dephasing and photon energy exchange.
It must therefore be retained when calculating
energy currents from the full reservoir coupling.

A Laplace transform converts the population convolutions into products.
For the ordering
$\boldsymbol p(t)=(p_0(t),p_+(t),p_-(t))^{\mathsf T}$,
we define
$\widehat{\boldsymbol p}(z)=\int_0^\infty dt\,e^{-zt}\boldsymbol p(t)$
and
$\widehat k_j^{d,u}(z)=\int_0^\infty d\tau\,e^{-z\tau}k_j^{d,u}(\tau)$,
initially for $\operatorname{Re}z>0$.
The photon flux becomes
$\widehat F_j(z)=\widehat k_j^d(z)\widehat p_+(z)
-\widehat k_j^u(z)\widehat p_-(z)$.
Let $\mathbb W_{\mathrm{el}}$ denote the electronic rate matrix
obtained by setting $F_j=0$ in
Eq.~\eqref{eq:app_population_memory_equations}.
The transformed photon kernel is
\begin{equation}
\widehat{\mathbb K}_{\mathrm{ph}}(z)
=\sum_{j=1,2}
\begin{pmatrix}
0&0&0\\
0&-\widehat k_j^d(z)&\widehat k_j^u(z)\\
0&\widehat k_j^d(z)&-\widehat k_j^u(z)
\end{pmatrix}.
\label{eq:app_laplace_photon_population_kernel}
\end{equation}
Transforming the population equations then gives
\begin{equation}
\widehat{\boldsymbol p}(z)
=\left[z\mathbb I-\mathbb W_{\mathrm{el}}
-\widehat{\mathbb K}_{\mathrm{ph}}(z)\right]^{-1}
\boldsymbol p(0),
\label{eq:app_laplace_population_solution}
\end{equation}
Here $\mathbb I$ is the identity matrix. The factorized preparation
gives no source term from initial system--reservoir correlations.
The electronic rate matrix and the photon kernel each have zero
column sums, so normalization gives
$\widehat p_0(z)+\widehat p_+(z)+\widehat p_-(z)=1/z$.
Inverse transformation of Eq.~\eqref{eq:app_laplace_population_solution}
recovers the full time dependence of the second-order secular equation.

The photon Markov reference replaces the earlier populations by
their values at the observation time and extends the delay
integrals to infinity.
Provided the kernels are integrable, this amounts to replacing
$\widehat{\mathbb K}_{\mathrm{ph}}(z)$ by
$\widehat{\mathbb K}_{\mathrm{ph}}(0)$.
The corresponding generator is
$\mathbb W_0=\mathbb W_{\mathrm{el}}
+\widehat{\mathbb K}_{\mathrm{ph}}(0)$, and the photon fluxes reduce to
\begin{subequations}
\label{eq:app_markov_photon_fluxes}
\begin{align}
F_1(t)&\simeq
\cos^4\!\left(\frac{\theta}{2}\right)
\left[\gamma_{\mathrm{ph}}(\nu_1)p_+(t)
-\gamma_{\mathrm{ph}}(-\nu_1)p_-(t)\right],\\
F_2(t)&\simeq
\sin^4\!\left(\frac{\theta}{2}\right)
\left[\gamma_{\mathrm{ph}}(\nu_2)p_+(t)
-\gamma_{\mathrm{ph}}(-\nu_2)p_-(t)\right].
\end{align}
\end{subequations}
Here $\gamma_{\mathrm{ph}}$ is the equilibrium spectrum defined in
the main text.
Integrability defines this reference, while short reservoir memory
is additionally required for accuracy during relaxation. We evolve
both descriptions from the same initial populations.

Stationarity is a separate limit.
If the kernels are integrable and the populations converge to a
unique attracting stationary state, then
$\boldsymbol p^{\mathrm{ss}}
=\lim_{z\to0^+}z\widehat{\boldsymbol p}(z)$ obeys
\begin{equation}
\left[\mathbb W_{\mathrm{el}}
+\widehat{\mathbb K}_{\mathrm{ph}}(0)\right]
\boldsymbol p^{\mathrm{ss}}=0,
\qquad
p_0^{\mathrm{ss}}+p_+^{\mathrm{ss}}+p_-^{\mathrm{ss}}=1.
\label{eq:app_stationary_population_condition}
\end{equation}
Thus the two descriptions have identical stationary populations
under these assumptions, although their relaxation can differ.
This conclusion does not require short memory.
Stationary heat currents additionally involve the energy-weighted
kernels, including the state-preserving photon channel, as
discussed in Appendix~\ref{app:stationary_solution}.

Probability conservation gives one zero eigenvalue of $\mathbb W_0$.
The other two eigenvalues are the Markov relaxation poles,
\begin{equation}
\lambda_{1,2}
=\frac{\operatorname{tr}\mathbb W_0
\pm\sqrt{2\operatorname{tr}(\mathbb W_0^2)
-(\operatorname{tr}\mathbb W_0)^2}}{2}.
\label{eq:app_markov_relaxation_poles}
\end{equation}
In the electronic wide-band limit,
$\operatorname{tr}\mathbb W_0=-\Gamma_L-\Gamma_R
-\sum_{j=1,2}[\widehat k_j^d(0)+\widehat k_j^u(0)]$.
The two poles can be real or form a complex-conjugate pair.
For an irreducible Markov generator their real parts are negative.

With photon memory retained, probability conservation yields
\begin{subequations}
\label{eq:app_memory_characteristic_equation}
\begin{align}
&\det\!\left[z\mathbb I-\mathbb W_{\mathrm{el}}
-\widehat{\mathbb K}_{\mathrm{ph}}(z)\right]
=z\Phi(z),
\label{eq:app_memory_characteristic_determinant}\\
&\Phi(z)
=(z-\lambda_1)(z-\lambda_2)+\Delta\Phi(z).
\label{eq:app_memory_characteristic_function}
\end{align}
\end{subequations}
Where the transformed kernels are regular, the nonstationary
poles satisfy $\Phi(z)=0$.
For the present transition network, direct evaluation gives
\begin{equation}
\begin{aligned}
&\Delta\Phi(z)\\
&\quad=
\left[z-(\mathbb W_{\mathrm{el}})_{00}
-(\mathbb W_{\mathrm{el}})_{--}\right]
\sum_{j=1,2}\left[\widehat k_j^d(z)-\widehat k_j^d(0)\right]\\
&\qquad+\left[z-(\mathbb W_{\mathrm{el}})_{00}
-(\mathbb W_{\mathrm{el}})_{++}\right]
\sum_{j=1,2}\left[\widehat k_j^u(z)-\widehat k_j^u(0)\right].
\end{aligned}
\label{eq:app_memory_characteristic_correction}
\end{equation}
The diagonal entries of $\mathbb W_{\mathrm{el}}$ are the negative
electronic escape rates from the indicated states.
Equation~\eqref{eq:app_memory_characteristic_correction} is exact
within the retained population equation.
It isolates the dependence on the Laplace variable discarded by
the Markov reference, without changing the physical Floquet
exchange frequencies $\nu_j$.

The local pole expansions below require distinct reference poles,
transformed kernels analytic in their neighborhoods, and pole
displacements small relative to the mode separation and the relevant
analyticity scales. Near coalescence, the full characteristic equation
must be solved. Because decaying modes lie in the left half-plane,
evaluation there requires either a convergence domain containing the
poles or an appropriate analytic continuation~\cite{Doetsch1974}.
Integrability at $z=0$ alone is insufficient. The real part in the
time-domain definitions of $k_j^{d,u}$ is taken before transformation;
taking the real part of the final expression at complex $z$ would
generally destroy its analyticity.

The relaxation poles can be estimated by expanding around the
Markov reference roots $\lambda_\ell$, with
$(\ell,\bar\ell)=(1,2)$ or $(2,1)$.
To identify the perturbative order, introduce
$\Phi_\epsilon(z)
=(z-\lambda_1)(z-\lambda_2)+\epsilon\Delta\Phi(z)$,
where $\epsilon$ is a bookkeeping parameter and the physical
equation corresponds to $\epsilon=1$.
Writing the nearby root as $z=\lambda_\ell+\delta z$ gives
\[
0=
(\lambda_\ell-\lambda_{\bar\ell})\delta z
+(\delta z)^2
+\epsilon\Delta\Phi(\lambda_\ell+\delta z).
\]
For distinct simple reference roots and an analytic correction,
$\delta z=O(\epsilon)$.
Expanding the last term gives
$\epsilon\Delta\Phi(\lambda_\ell+\delta z)
=\epsilon\Delta\Phi(\lambda_\ell)
+\epsilon\Delta\Phi'(\lambda_\ell)\delta z
+O(\epsilon(\delta z)^2)$.
Both $(\delta z)^2$ and
$\epsilon\Delta\Phi'(\lambda_\ell)\delta z$
are therefore second order in $\epsilon$.
Keeping only first-order terms yields
$(\lambda_\ell-\lambda_{\bar\ell})\delta z
+\epsilon\Delta\Phi(\lambda_\ell)=O(\epsilon^2)$.
Setting $\epsilon=1$, the leading pole estimate is
\begin{equation}
z_\ell\simeq
\lambda_\ell
-\frac{\Delta\Phi(\lambda_\ell)}
{\lambda_\ell-\lambda_{\bar\ell}}.
\label{eq:app_first_order_memory_pole}
\end{equation}
The correction depends on the kernel dispersion at the reference
pole and on the separation of the reference modes.

Alternatively, we set $\epsilon=1$ from the outset and linearize
the full characteristic function in the root displacement.
This gives
\[
0\simeq
\Delta\Phi(\lambda_\ell)
+
\left[
\lambda_\ell-\lambda_{\bar\ell}
+\Delta\Phi'(\lambda_\ell)
\right]\delta z.
\]
Here the derivative term is retained because it is linear in
$\delta z$.
Solving this equation gives the first Newton update,
\begin{equation}
z_\ell^{[1]}
=
\lambda_\ell
-\frac{\Delta\Phi(\lambda_\ell)}
{2\lambda_\ell-\operatorname{tr}\mathbb W_0
+\Delta\Phi'(\lambda_\ell)}.
\label{eq:app_first_memory_pole_iteration}
\end{equation}
We used
$\lambda_1+\lambda_2=\operatorname{tr}\mathbb W_0$;
the prime denotes differentiation with respect to $z$.
Equivalently,
$z_\ell^{[1]}=\lambda_\ell-\Phi(\lambda_\ell)/\Phi'(\lambda_\ell)$.

Equation~\eqref{eq:app_first_order_memory_pole} gives the term
linear in $\epsilon$. The Newton estimate in
Eq.~\eqref{eq:app_first_memory_pole_iteration} agrees to this
order. It retains the full local slope but omits the term
quadratic in the pole displacement, so it is not a complete
second-order expansion. Both estimates apply to simple real
or complex poles under the analyticity conditions stated above.

Further updates follow from the same scalar equation,
starting from $z_\ell^{[0]}=\lambda_\ell$,
\begin{equation}
z_\ell^{[n+1]}
=z_\ell^{[n]}
-\frac{(z_\ell^{[n]}-\lambda_1)(z_\ell^{[n]}-\lambda_2)
+\Delta\Phi(z_\ell^{[n]})}
{2z_\ell^{[n]}-\lambda_1-\lambda_2
+\Delta\Phi'(z_\ell^{[n]})}.
\label{eq:app_memory_pole_iteration}
\end{equation}
Setting $n=0$ recovers
Eq.~\eqref{eq:app_first_memory_pole_iteration},
while $n=1$ gives the second update.
Convergence is local: the starting estimate must be sufficiently
close to an isolated simple root, and the derivative in the
denominator must remain nonzero.
This iteration refines the solution of the retained characteristic
equation without expanding the kernels about $z=0$.

For comparison, the explicit perturbative expansion through
second order is
\begin{equation}
\begin{aligned}
z_\ell(\epsilon)={}&\lambda_\ell
-\epsilon\frac{\Delta\Phi(\lambda_\ell)}
{\lambda_\ell-\lambda_{\bar\ell}}\\
&+\epsilon^2\left[
\frac{\Delta\Phi(\lambda_\ell)\Delta\Phi'(\lambda_\ell)}
{(\lambda_\ell-\lambda_{\bar\ell})^2}
-\frac{[\Delta\Phi(\lambda_\ell)]^2}
{(\lambda_\ell-\lambda_{\bar\ell})^3}
\right]+O(\epsilon^3).
\end{aligned}
\label{eq:app_second_order_memory_poles}
\end{equation}
The two second-order terms arise from the variation of the
memory correction and the curvature of the reference
characteristic polynomial, respectively.
At $\epsilon=1$, the displacement conditions stated above apply.
Neither additional Newton updates nor higher orders in $\epsilon$
increase the microscopic order of the underlying Born kernel: these
refinements improve accuracy within the retained second-order
equation.

The pole equations are complex-valued, although the time-domain
population kernels are real.
Their transforms satisfy
$\widehat k_j^{d,u}(z^*)=[\widehat k_j^{d,u}(z)]^*$
where the same analytic continuation is used.
A simple real reference pole remains real under a sufficiently
small real perturbation within such a regular neighborhood.
In that case the leading correction changes relaxation without
generating an oscillation frequency.
Real initial guesses also remain real under Newton iteration
where $\Phi$ and $\Phi'$ are real on the real axis; such an
iteration cannot by itself locate a nonreal pair emerging after
a mode collision.
Complex poles or additional modes must instead be assessed from
the full characteristic equation.
This calculation describes Floquet populations and excludes the
evolution of off-diagonal Floquet density-matrix elements. It
therefore does not determine frequency shifts of those coherences.

The pole locations alone do not determine the transient response.
For a simple pole $z_\ell$, let $\boldsymbol r_\ell$ and
$\boldsymbol l_\ell^{\mathsf T}$ be right and left null vectors of
$z_\ell\mathbb I-\mathbb W_{\mathrm{el}}
-\widehat{\mathbb K}_{\mathrm{ph}}(z_\ell)$.
The corresponding residue contributes
\begin{equation}
\boldsymbol p_\ell(t)
=e^{z_\ell t}
\frac{\boldsymbol r_\ell
\boldsymbol l_\ell^{\mathsf T}\boldsymbol p(0)}
{\boldsymbol l_\ell^{\mathsf T}
\left[\mathbb I-\widehat{\mathbb K}_{\mathrm{ph}}'(z_\ell)\right]
\boldsymbol r_\ell}.
\label{eq:app_memory_pole_residue}
\end{equation}
The kernel derivative therefore also changes the mode amplitudes.
When the stationary pole and the two modes connected to the
Markov poles are isolated, the inverse transform can be organized
as
$\boldsymbol p(t)=\boldsymbol p^{\mathrm{ss}}
+\boldsymbol p_1(t)+\boldsymbol p_2(t)
+\boldsymbol p_{\mathrm{rem}}(t)$.
The remainder contains other poles and any branch-cut
contributions; such nonexponential contributions can matter
during the initial buildup of reservoir correlations or for
long-time tails~\cite{Doetsch1974,DiVincenzoLoss2005}.
Approximating the dynamics by only the two relaxation modes
requires this remainder to be small over the interval considered.

The integrated kernels determine the stationary balance. Their
dependence on the Laplace variable also determines the relaxation
poles and their residues. Equations~\eqref{eq:app_first_order_memory_pole}
and \eqref{eq:app_first_memory_pole_iteration} give the leading
perturbative shift and the first Newton estimate, respectively;
Eqs.~\eqref{eq:app_memory_pole_iteration}
and \eqref{eq:app_second_order_memory_poles} give the corresponding
refinements. Appendix~\ref{app:stationary_solution} connects the
populations to the reservoir currents and the energy balance.

\begin{widetext}

\section{Reservoir currents and the analytical Markov reference}
\label{app:stationary_solution}

We use the second-order kernels of Appendix~\ref{app:nonmarkov_derivation}
to derive the time-dependent reservoir currents and their stationary
limits. Currents are positive into the system, and $P_{\mathrm{drv}}>0$
denotes work supplied per unit time by the periodic drive.

For an observable $O_b$ of reservoir $b$ commuting with $H_B$,
the current is $J_b^O(t)=-d\langle O_b\rangle/dt$.
Its interaction-picture operator is $-i[V_{b,I}(t),O_b]$.
Its expectation vanishes in the factorized zeroth-order state;
inserting the first-order correction to the total state gives
\begin{equation}
J_b^O(t)
=-\int_0^t dt'\,
\operatorname{Tr}_{SB}
\left\{
[[V_{b,I}(t),O_b],V_{b,I}(t')]
[\rho_I(t')\otimes\rho_B]
\right\}.
\label{eq:app_microscopic_memory_current}
\end{equation}
Cross terms between independent reservoirs vanish.
The state at the earlier time is retained, consistently with the
Born memory equation.

For the electronic contacts, the same Markov and secular reductions
as in Appendix~\ref{app:nonmarkov_derivation} give
$I_\alpha^N=-d\langle N_\alpha\rangle/dt$ and
$J_\alpha^E=-d\langle H_\alpha\rangle/dt$ directly in terms of
the current populations.
Using the wide-band couplings $\Gamma_\alpha$, we obtain
\begin{subequations}
\label{eq:app_electronic_currents}
\begin{align}
&I_\alpha^N(t)
=\sum_{r=\pm}\Gamma_\alpha|v_{\alpha r}|^2
\left\{f_\alpha(E_{\alpha r})p_0(t)
-[1-f_\alpha(E_{\alpha r})]p_r(t)\right\},
\label{eq:app_electronic_particle_current}\\
&J_\alpha^Q(t)
=\sum_{r=\pm}(E_{\alpha r}-\mu_\alpha)
\Gamma_\alpha|v_{\alpha r}|^2
\left\{f_\alpha(E_{\alpha r})p_0(t)
-[1-f_\alpha(E_{\alpha r})]p_r(t)\right\}.
\label{eq:app_electronic_heat_current}
\end{align}
\end{subequations}
Here $J_\alpha^Q=J_\alpha^E-\mu_\alpha I_\alpha^N$,
$E_{Lr}=\varepsilon_r$, and
$E_{Rr}=\varepsilon_r-\Omega$.
The amplitudes $v_{\alpha r}$ are those defined in
Appendix~\ref{app:floquet}.
These expressions also apply to transient populations obtained from
the photon memory equation.

For the photon reservoir, the energy commutator in
Eq.~\eqref{eq:app_microscopic_memory_current} introduces the
energy-weighted correlation
\begin{equation}
C_{\mathrm{ph},E}(\tau)
=i\partial_\tau C_{\mathrm{ph}}(\tau)
=\int_0^\infty\frac{d\omega}{2\pi}\,
\omega\Gamma_{\mathrm{ph}}(\omega)
\left\{[n_h(\omega)+1]e^{-i\omega\tau}
-n_h(\omega)e^{i\omega\tau}\right\}.
\label{eq:app_weighted_photon_correlation}
\end{equation}
The relative minus sign distinguishes energy deposited in and
extracted from the reservoir.
We assume that the energy-weighted integrals are well defined.
Since the photon chemical potential vanishes, its energy current is
also the heat current,
\begin{equation}
J_h^Q(t)
=-2\operatorname{Re}\int_0^t d\tau\,
C_{\mathrm{ph},E}(\tau)
\operatorname{Tr}_S
\left[S_I(t)S_I(t-\tau)\rho_I(t-\tau)\right].
\label{eq:app_photon_memory_current}
\end{equation}
This expression retains all photon coupling components and the
Floquet coherences present in the full memory equation.

For the population description, we apply the same photon secular
averaging to the current as to the dynamics in
Appendix~\ref{app:nonmarkov_derivation}.
Substituting the Floquet components gives
\begin{equation}
\begin{aligned}
J_h^Q(t)
={}&-2\operatorname{Re}\int_0^t d\tau\,
C_{\mathrm{ph},E}(\tau)
\Bigg\{
\cos^4\!\left(\frac{\theta}{2}\right)
\left[p_+(t-\tau)e^{i\nu_1\tau}
+p_-(t-\tau)e^{-i\nu_1\tau}\right]\\
&\qquad+
\sin^4\!\left(\frac{\theta}{2}\right)
\left[p_+(t-\tau)e^{i\nu_2\tau}
+p_-(t-\tau)e^{-i\nu_2\tau}\right]\\
&\qquad+
2\sin^2\!\left(\frac{\theta}{2}\right)
\cos^2\!\left(\frac{\theta}{2}\right)
[p_+(t-\tau)+p_-(t-\tau)]\cos(\Omega\tau)
\Bigg\}.
\end{aligned}
\label{eq:app_secular_photon_memory_current}
\end{equation}
The first two terms change the occupied Floquet state. The third
preserves that state and contributes to the heat current despite
cancelling from the population equations.
Before the Markov limit, photon energy is weighted by $\omega$
inside $C_{\mathrm{ph},E}$.
Consequently, the heat current cannot generally be obtained by
multiplying the population-transfer fluxes $F_j(t)$ by $-\nu_j$.
The state-preserving contribution also has no fixed sign at finite
times, since its memory integral contains oscillatory factors.

Particle conservation gives
$d[p_+(t)+p_-(t)]/dt=I_L^N(t)+I_R^N(t)$.
The chemical work delivered to the leads per unit time is
$P_{\mathrm{el}}(t)=-\mu_L I_L^N(t)-\mu_R I_R^N(t)$;
it reduces to $(\mu_R-\mu_L)I_L^N$ only when the two lead currents
are equal and opposite.
The microscopic drive power is
$P_{\mathrm{drv}}(t)
=\operatorname{Tr}_S[\rho(t)\dot H_S(t)]$.
For the time-independent laboratory-frame interaction
$V=V_{\mathrm{tun}}+V_{\mathrm{ph}}$, exact energy conservation reads~\cite{Kato2016}
\begin{equation}
\frac{d}{dt}
\left[\langle H_S(t)\rangle+\langle V\rangle\right]
=P_{\mathrm{drv}}(t)+J_L^E(t)+J_R^E(t)+J_h^Q(t).
\label{eq:app_transient_energy_balance}
\end{equation}
During startup, $d\langle V\rangle/dt$ can contribute at the
same order as the reservoir currents. We evaluate the drive power
from the right-dot occupation $n_R=d_R^\dagger d_R$. For the hopping
phase in Eq.~\eqref{eq:driven_dqd_hamiltonian}, its Heisenberg
equation gives $P_{\mathrm{drv}}/\Omega
=I_R^N+i\langle[V_{\mathrm{ph}},n_R]\rangle
-d\langle n_R\rangle/dt$.
Resolving the commutator into the same Floquet components as the
population kernel gives $i\langle[V_{\mathrm{ph}},n_R]\rangle
=F_0(t)-F_1(t)+F_2(t)$ to the retained order. Here
$F_0(t)$ is the forward-minus-reverse flux of the state-preserving
component, with both directions weighted by the occupied population:
\[
F_0(t)=-4\sin^2(\theta/2)\cos^2(\theta/2)
\int_0^t d\tau\,\sin(\Omega\tau)\operatorname{Im}C_{\mathrm{ph}}(\tau)
\big[p_+(t-\tau)+p_-(t-\tau)\big].
\]
The numerical energy balance retains the photon interaction energy;
the Markov treatment of the leads does not resolve electronic
contact-energy transients.

In a periodic regime of period $2\pi/\Omega$, bounded periodic
system and interaction energies have zero period-averaged derivative.
With an overbar denoting this average,
$\overline P_{\mathrm{drv}}+\overline J_L^E
+\overline J_R^E+\overline J_h^Q=0$ and
$\overline I_L^N=-\overline I_R^N$.
These identities apply independently of whether the state is
Floquet diagonal.

We now specialize to the stationary Markov reference, retaining the
same resolved Floquet channels and replacing the photon memory
integrals by their infinite-time values.
In the following, $p_r^{\mathrm{ss}}$ are constant Floquet
populations, and currents without a time argument are period averaged.
The electronic currents follow from
Eq.~\eqref{eq:app_electronic_currents} by setting $p_r(t)=p_r^{\mathrm{ss}}$.

The stationary populations follow by setting the time derivatives
in Eq.~\eqref{eq:app_population_memory_equations} to zero and
using the Markov expressions for the photon fluxes.
Eliminating $p_0^{\mathrm{ss}}$ through
$p_0^{\mathrm{ss}}=1-p_+^{\mathrm{ss}}-p_-^{\mathrm{ss}}$
leaves two linear equations for the occupied populations.
For an irreducible transition network, these equations determine a
unique normalized stationary state with positive populations.
The state-preserving photon component does not enter the population
equations and therefore leaves this stationary state unchanged when
the state-changing channel coefficients are held fixed.

The photon heat current in the Markov reference separates into
state-changing and state-preserving contributions,
$J_h^Q=J_{h,\mathrm{flip}}^Q+J_{h,\mathrm{pres}}^Q$, with

\begin{subequations}
\label{eq:app_photon_heat_currents}
\begin{align}
&\begin{aligned}
J_{h,\mathrm{flip}}^Q
={}&-\nu_1\cos^4\!\left(\frac{\theta}{2}\right)
\left[\gamma_{\mathrm{ph}}(\nu_1)p_+^{\mathrm{ss}}
-\gamma_{\mathrm{ph}}(-\nu_1)p_-^{\mathrm{ss}}\right]
-\nu_2\sin^4\!\left(\frac{\theta}{2}\right)
\left[\gamma_{\mathrm{ph}}(\nu_2)p_+^{\mathrm{ss}}
-\gamma_{\mathrm{ph}}(-\nu_2)p_-^{\mathrm{ss}}\right],
\end{aligned}
\label{eq:app_markov_photon_flip_current}\\
&J_{h,\mathrm{pres}}^Q
=-\Omega\sin^2\!\left(\frac{\theta}{2}\right)
\cos^2\!\left(\frac{\theta}{2}\right)
\Gamma_{\mathrm{ph}}(\Omega)
(p_+^{\mathrm{ss}}+p_-^{\mathrm{ss}}).
\label{eq:app_markov_photon_preserving_current}
\end{align}
\end{subequations}

The second expression follows from
$\gamma_{\mathrm{ph}}(\Omega)-\gamma_{\mathrm{ph}}(-\Omega)
=\Gamma_{\mathrm{ph}}(\Omega)$ and is nonpositive.
Thus the state-preserving channel dissipates energy into the photon
reservoir in this reference.
Its explicit Bose factors cancel, although its magnitude can depend
on temperature through the populations.
For the state-changing channels, the signed frequencies must be kept;
in particular, a forward transition in channel $1$ absorbs energy
when $\nu_1<0$.

Stationarity gives $I_L^N=-I_R^N$ and
$P_{\mathrm{el}}=(\mu_R-\mu_L)I_L^N$.
Using the electronic exchange energies and occupied-state balance,
the drive power is
\begin{equation}
\begin{aligned}
P_{\mathrm{drv}}
={}&\Omega I_R^N
-\Omega\cos^4\!\left(\frac{\theta}{2}\right)
\left[\gamma_{\mathrm{ph}}(\nu_1)p_+^{\mathrm{ss}}
-\gamma_{\mathrm{ph}}(-\nu_1)p_-^{\mathrm{ss}}\right]\\
&+\Omega\sin^4\!\left(\frac{\theta}{2}\right)
\left[\gamma_{\mathrm{ph}}(\nu_2)p_+^{\mathrm{ss}}
-\gamma_{\mathrm{ph}}(-\nu_2)p_-^{\mathrm{ss}}\right]
+\Omega\sin^2\!\left(\frac{\theta}{2}\right)
\cos^2\!\left(\frac{\theta}{2}\right)
\Gamma_{\mathrm{ph}}(\Omega)
(p_+^{\mathrm{ss}}+p_-^{\mathrm{ss}}).
\end{aligned}
\label{eq:app_drive_power}
\end{equation}
The state-preserving contribution equals
$-J_{h,\mathrm{pres}}^Q\geq0$.
The resulting currents satisfy
\begin{subequations}
\label{eq:app_stationary_first_law}
\begin{align}
&P_{\mathrm{drv}}+J_L^E+J_R^E+J_h^Q=0,\\
&P_{\mathrm{el}}=P_{\mathrm{drv}}+J_L^Q+J_R^Q+J_h^Q.
\end{align}
\end{subequations}
The total drive power is independent of the quasienergy
representatives because it is fixed by physical reservoir currents.

A direct evaluation of
$\overline{\operatorname{Tr}_S[\rho(t)\dot H_S(t)]}$
requires the density-matrix corrections at the same order as these
currents.
For the present drive, inserting only the leading Floquet-diagonal
state makes this expression vanish and misses the required correction.
The stationary power above follows from the reservoir currents and
period-averaged conservation law; it does not by itself determine
the microscopic driving power during relaxation.

Thermal reservoir statistics give
$f_\alpha(E)/[1-f_\alpha(E)]
=e^{-(E-\mu_\alpha)/T_c}$ and
$\gamma_{\mathrm{ph}}(\nu_j)/\gamma_{\mathrm{ph}}(-\nu_j)
=e^{\nu_j/T_h}$ for supported forward--reverse pairs.
Together with stationary population balance, these relations
give the entropy-production inequality
$-(J_L^Q+J_R^Q)/T_c-J_h^Q/T_h\geq0$~\cite{Spohn1978,CuetaraNJP15}.
For $T_h>T_c$, $J_h^Q>0$, and
$P_{\mathrm{el}}-P_{\mathrm{drv}}>0$, the net thermal efficiency is
\begin{equation}
\eta_{\mathrm{net}}
=\frac{P_{\mathrm{el}}-P_{\mathrm{drv}}}{J_h^Q}
\leq1-\frac{T_c}{T_h}.
\label{eq:app_net_efficiency_bound}
\end{equation}
It measures net work extraction after accounting for the drive.
When $P_{\mathrm{drv}}>0$, the electrical conversion ratio
$P_{\mathrm{el}}/(J_h^Q+P_{\mathrm{drv}})$ is a different quantity.
During relaxation the system energy and entropy need not return
to their initial values, so the stationary bound does not apply.

Several limits check the reference expressions.
Suppressing only $\Gamma_{\mathrm{ph}}(\Omega)$, at fixed remaining
channel coefficients, leaves the stationary populations and
electronic currents unchanged while removing the state-preserving
heat loss and its drive-power cost.
For $g\to0$ away from unresolved degeneracies, the Floquet states
become localized, the state-preserving contribution vanishes, and
the remaining terms in Eq.~\eqref{eq:app_drive_power} cancel to give
$P_{\mathrm{drv}}\to0$.
In this undriven limit, if all reservoirs share one temperature
and the two leads share one chemical potential,
$p_\alpha^{\mathrm{eq}}/p_0^{\mathrm{eq}}
=e^{-(\epsilon_\alpha-\mu)/T}$, and all currents vanish.

For continuous contact and absolutely integrable population and
energy-current kernels, each convolution tends to the integrated
kernel times its source population if that population converges.
For a unique stationary population vector, this gives the same
balance as the Markov reference and the same stationary mean currents,
including the photon heat current in Eq.~\eqref{eq:app_photon_heat_currents}.

\end{widetext}

\bibliography{RefDQD}

\end{document}